\documentclass[letterpaper]{article}
\let\appendixAddContentsLine\addcontentsline
\usepackage[preprint]{aaai2027}
\usepackage[hyphens]{url}
\usepackage{graphicx}
\usepackage{natbib}
\usepackage{caption}
\usepackage{amsmath,amssymb}
\usepackage{enumitem}
\usepackage{booktabs,multirow,rotating,colortbl}
\definecolor{best}{HTML}{B0CBDC}
\definecolor{second}{HTML}{D7E5EE}
\newcommand{\shortname}{CRAFT}
\title{CRAFT: Correcting Credit Misattribution through Structure-Guided Reallocation for Feature Selection in Recommender Systems}
\author{
    Huishi Luo\textsuperscript{\rm 1},
    Suixin Zhang\textsuperscript{\rm 2},
    Wei Chen\textsuperscript{\rm 1},
    Yiqing Wu\textsuperscript{\rm 3},\\
    Longrui Chen\textsuperscript{\rm 4},
    Fuzhen Zhuang\textsuperscript{\rm 1}\corresponding,
    Hao Geng\textsuperscript{\rm 5}
}
\affiliations{
    \textsuperscript{\rm 1}School of Artificial Intelligence, Beihang University, Beijing, China\\
    \textsuperscript{\rm 2}School of Information and Software Engineering, University of Electronic Science and Technology of China, Chengdu, China\\
    \textsuperscript{\rm 3}Institute of Computing Technology, Chinese Academy of Sciences, Beijing, China\\
    \textsuperscript{\rm 4}School of Computer Science, University of Leeds, Leeds, UK\\
    \textsuperscript{\rm 5}SKLSDE, School of Computer Science, Beihang University, Beijing, China\\
    hsluo2000@buaa.edu.cn, suixinz0504@gmail.com, chenwei23@buaa.edu.cn,\\
    wuyiqing20s@ict.ac.cn, sclch@leeds.ac.uk, \{zhuangfuzhen, genghao\}@buaa.edu.cn
}

\begin{document}

\maketitle

\begin{abstract}
Feature selection is a critical step for optimizing large-scale deep recommendation systems. Most existing methods follow a score-only paradigm that assigns an independent scalar importance score to each feature field.
However, such methods are prone to an \emph{early-score lock-in} phenomenon: features favored during early optimization become entrenched through representation co-adaptation, preventing informative but initially underestimated features from recovering their utility.
Furthermore, they fail to eliminate structural redundancy among highly correlated features.
Consequently, the model inevitably converges on a suboptimal feature subset.
To address these issues, we propose \shortname{}, a structure-aware feature selection framework that explicitly models inter-feature dependencies to rectify credit misallocation.
Specifically, \shortname{} parameterizes feature dependencies in a differentiable manner and propagates feature representations over the learned graph, enabling the dependency structure to be jointly optimized with the recommendation objective.
Additionally, we introduce causally-inspired counterfactual interventions over multiple features to estimate their joint effects, such as synergy and interference, which guide hierarchical credit reallocation along the learned dependency paths.
Extensive experiments on four public datasets and five backbones demonstrate that \shortname{} significantly outperforms existing methods. The learned dependency graph not only improves performance but also provides transparent insights into feature relationships, offering actionable guidance for subsequent feature engineering.
\end{abstract}

\begin{links}
    \link{Code}{https://github.com/Chrissie-Law/CRAFT-Feature-Selection}
\end{links}

\section{Introduction}
\label{sec:intro}

Deep learning-based recommender systems (DRSs) fundamentally rely on input feature fields such as users, items, and context~\cite{heaton2016empirical, wegmeth2022impact}. While incorporating an extensive array of features can potentially enhance predictive accuracy~\cite{zhang2026multi}, it simultaneously incurs substantial computational overhead and exposes the model to irrelevant or redundant signals.
To mitigate these issues, \emph{feature selection} has become an essential practice in industrial recommender systems, aiming to select an optimal subset of features that maximizes downstream predictive performance~\cite{warkiani2025comprehensive, liang2026afe}.

Feature selection methods for recommendation have evolved from traditional machine learning like Lasso~\cite{tibshirani1996lasso,friedman2001gbdt}, to recent deep learning approaches, including gate-based~\cite{wang2022autofield, lyu2023optfs} and sensitivity-based methods~\cite{zhang2023shark, wang2026fairfs, jia2024erase}.
In general, most modern feature selection follows a common paradigm: estimate per-field scalar importance/credit scores for individual feature and select a compact subset accordingly. However, due to the massive combinatorial search space ($2^N$) and the absence of explicit supervision signals, existing feature selection methods exhibit high sensitivity to parameter initialization and data distributions~\cite{nogueira2017stability,jia2024erase}. During early optimization, models typically prioritize features with strong initial correlations to rapidly minimize the overall loss. As training progresses, the model forms heavily co-adapted representations, which rigidly restrict the exploration of novel feature combinations and inherently lead to severe \textbf{credit misallocation}.

\begin{figure}[!t]
    \centering
    \includegraphics[width=0.46\textwidth, trim=0 10 0 0, clip]{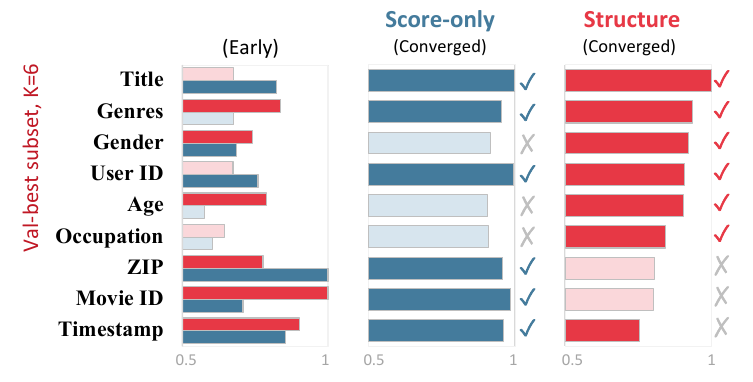}
    \caption{Illustration of credit misallocation in score-only methods versus structure-aware reallocation.
    }
    \label{fig:misattribution}
\end{figure}

Figure~\ref{fig:misattribution} illustrates this \emph{early-score lock-in} phenomenon.
Score-only methods (e.g., AutoField~\cite{wang2022autofield}) persistently lock onto features that establish an early advantage (accounting for nearly all final selections). Consequently, inherently predictive features (e.g., \texttt{Gender}, \texttt{Age}) that emerge later fail to surpass these early dominants, inevitably forcing the model to converge on a suboptimal feature subset.
Furthermore, existing methods struggle to eliminate \textbf{structural redundancy}. For example, \texttt{Movie ID} and \texttt{Title} share a nearly bijective mapping, thus incorporating both yields negligible additional predictive information. Nevertheless, since both individually exhibit strong statistical correlations with the prediction target, score-only methods tend to assign high importance to both. Identifying and removing such redundancy is challenging for existing method, or it often requires repeated trial-and-error evaluation, which entails a computationally expensive combinatorial search over feature subsets.

We argue that an ideal feature selection method should not simply preserve early-dominant features, but provide an explicit mechanism to correct potentially misallocated credit before making the final selection decision. Specifically, it should leverage cross-feature dependencies to redistribute feature credit, allowing informative but initially underestimated features to recover their utility while suppressing redundant ones.
To this end, we introduce \shortname{}, a framework that explicitly models inter-feature dependencies to rectify suboptimal credit allocations. Even when the initial feature scores assignment are biased, it enables the model to systematically propagate and adjust feature credit based on the learned dependency structure, preventing the model from locking into early shortcuts. Developing such a framework raises three key challenges:
(i) How to efficiently learn the feature dependency structure under the exponentially large search space of $2^{\Theta(N^2)}$?
(ii) How to integrate the learned dependency structure into the recommender model for task-oriented supervision?
(iii) How to accurately allocate feature credit under high-order feature interactions, where individual importance may not reflect joint utility such as synergy and redundancy?

Specifically, \shortname{} addresses these challenges as follows:
(i) For efficient structure discovery, we parameterize cross-feature dependencies in a differentiable manner, enabling lightweight end-to-end learning of the feature-level dependency graph with only $O(N^2)$ parameters.
(ii) To align the learned structure with the recommendation objective, we propagate feature representations over the learned graph and jointly optimize the structure with the recommender model, allowing the discovered dependencies to receive task-oriented supervision.
(iii) To achieve interaction-aware credit allocation, we employ causal-inspired counterfactual \emph{do}-interventions to estimate the joint effects of multiple features, and further reallocate feature credit along dependency paths based on learned structural weights.

We summarize the contributions of this work as follows:
\begin{itemize}[leftmargin=*, nosep]
    \item We introduce \shortname{}, a structure-aware feature selection framework for large-scale recommender systems that moves beyond score-only selection by explicitly modeling feature dependencies. The learned dependency graph provides an interpretable view of feature relationships and offers actionable insights for subsequent feature engineering, such as feature combination and data collection.

    \item We design an efficient differentiable structure learning and propagation mechanism, enabling jointly the discovery of feature dependencies with the recommendation objective. Furthermore, we introduce a multi-feature intervention mechanism to estimate combinational feature interactions (e.g., synergy and interference), which guide the hierarchical reallocation of accurate credit assignment along the learned dependency structure.

    \item Experiments on four public datasets and five recommendation backbones show that \shortname{} significantly outperforms existing methods, while simultaneously providing clear and intuitive dependency graphs that enhance interpretability.
\end{itemize}

\section{Related Work}

\textbf{Feature Selection in Recommendation.}
Feature selection identifies and retains the most relevant features for recommender systems, aiming to improve both model performance and efficiency. Traditional shallow methods, such as Lasso~\cite{tibshirani1996lasso} and XGBoost~\cite{chen2016xgboost}, have been broadly applied in machine learning. Recent methods introduce learnable gates to select informative features at the field or value level~\cite{wang2022autofield,lin2022adafs,guo2022lpfs,lyu2023optfs,jia2024erase}, or estimate feature importance from model gradients and output perturbations~\cite{fisher2019permutation,zhang2023shark,wang2023sfs,wang2026fairfs}. MARLFS~\cite{liu2023marlfs} further formulates feature selection as a multi-agent reinforcement learning problem and uses GCNs to learn feature representations, but incurs substantial search cost.
Our work moves beyond scalar score estimation by explicitly learning a task-coupled inter-field dependency structure, and using it to derive interaction-aware feature credits for selection.

\textbf{Causal Feature Selection.} Causal feature selection emphasizes leveraging causation rather than correlation to enhance the interpretability, robustness, and fairness of predictive models~\cite{yu2020causality,moraffah2024machine,wang2026fairfs}. Representative methods, such as MMMB~\cite{tsamardinos2003mmmb} and MNMI-CFS~\cite{hu2025mnmi}, typically construct local causal structures via conditional-independence tests or mutual information to identify a compact, non-redundant feature subset.
However, these search-based paradigms rely on iterative forward-backward updates, primarily restricting their application to conventional, small-scale domains (e.g., biology~\cite{dong2023geass} and finance~\cite{zhang2014stock} with $\sim 10^4$ instances). In contrast, we employs a lightweight, differentiable module that scales to large-scale recommendation datasets through end-to-end optimization, avoiding computationally expensive subset search procedures.

\section{Method}

\subsection{Problem Definition}

Let $\mathcal{X}=\{X_1,\dots,X_N\}$ denote $N$ input feature fields and $Y$ the prediction target. Our goal is to select a subset $\mathcal{S}\subset\mathcal{X}$ with $|\mathcal{S}|=K$ that maximizes recommendation performance. We achieve this by:
(1) learning the underlying dependency structure among features as a Directed Acyclic Graph (DAG) $G=(\mathcal{V},\mathcal{E})$, where $\mathcal{V}=\mathcal{X} \cup \{Y\}$ and each edge $E_{i,j} \in \mathcal{E}$ signifies a direct dependency $X_i \to X_j$;
\quad (2) leveraging $G$ to identify and select the most importance features.

\subsection{Overview}

\begin{figure*}[!t]
    \centering
    \begin{minipage}[b]{1\linewidth}
    \centering
    \includegraphics[width=0.95\linewidth, trim=-10 0 -10 0, clip]{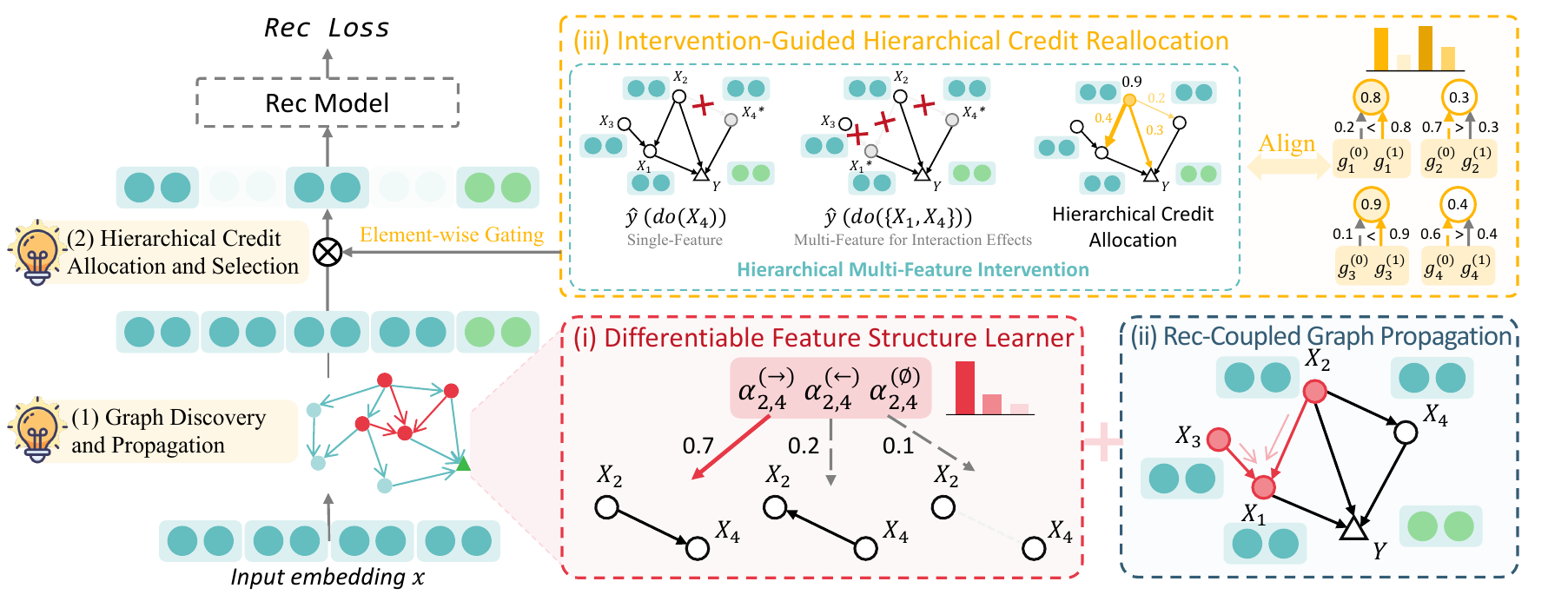}
    \end{minipage}
    \caption{The \shortname{} framework. (i) The Differentiable Feature Structure Learner (DFSL) efficiently discovers a feature-level dependency graph. (ii) The Recommendation-Coupled Graph Propagation (RCGP) layer then refines feature representations by propagating information along the learned dependencies. (iii) The Intervention-Guided Hierarchical Credit Reallocation (IHCR) quantifies each feature's credit via counterfactual intervention, hierarchically reallocates these scores, and uses the resulting structure-aware credits to guide the final feature selection gates.}
    \label{fig:model}
\end{figure*}

As illustrated in Figure~\ref{fig:model}, \shortname{} is composed of three modules:

(i) \textbf{Differentiable Feature Structure Learner (DFSL)} parameterizes the relationship for each feature pair $(X_i, X_j)$ as a categorical choice among three options: $X_i\!\rightarrow\!X_j$, $X_j\!\rightarrow\!X_i$, or no direct edge.
This enables learning a probabilistic directed acyclic graph and helps address the structural blindness of existing methods.

(ii) \textbf{Recommendation-Coupled Graph Propagation (RCGP)} layer utilizes this learned structure to propagate feature embeddings.

(iii) \textbf{Intervention-Guided Hierarchical Credit Reallocation (IHCR)} grounds feature selection in estimated credits on the structure.
It first estimates each feature's contribution through causal-inspired counterfactual interventions on the learned dependency graph, considering both individual and interaction effects. It then reallocates these credits along graph paths and aligns the final feature selection weights with the allocated credits.

Finally, \shortname{} follows a standard two-stage training paradigm~\cite{wang2022autofield, liu2024multifs}. In the \emph{search} stage, the dependency graph and differentiable feature selection controller are jointly optimized with a backbone recommender. In the \emph{retraining} stage, a hard subset of top-$K$ features with the highest learned weights is selected to retrain the backbone from scratch.
This decoupling mechanism ensures \shortname{} acts as a model-agnostic, plug-and-play module compatible with any recommendation architecture.

\subsection{Differentiable Feature Structure Learner}
\label{sec:DFSL}

Credit correction requires an explicit cross-field structure, but directly searching all possible graphs results in an intractably large upper bound on complexity of $2^{\Theta(N^2)}$.
While various methods~\cite{duong2025DrBO, liu2023automated, nazaret2024extremely} attempt to prune this search space through heuristic scoring or reinforcement learning-based search, they still introduce unacceptable computational overhead for recommender systems, which typically involve hundreds of features and tens of millions of interaction logs.

To address this challenge, we design a lightweight Differentiable Feature Structure Learner that can be trained jointly with the recommendation model. We append the prediction target as a special node $X_{N+1}=Y$ within the dependency graph.
For any pair of distinct nodes $X_i, X_j$ (where $i \neq j$), a DAG structure permits only one of three possibilities: a directed edge from $X_i \to X_j$, a directed edge from $X_j \to X_i$, or no edge between them.
Inspired by \cite{padh2025wrongdag}, we utilize $N \times (N-1)/2$ parallel three-way logits to select graph edges. Specifically, for each unique pair $(i, j)$ where $1 \le i < j \le N+1$, we define a 3-dimensional logit vector $ \boldsymbol{\alpha}_{i,j} = (\alpha^{(\rightarrow)}_{i,j}, \alpha^{(\leftarrow)}_{i,j}, \alpha^{(\varnothing)}_{i,j})$. Here, $\alpha^{(\rightarrow)}_{i,j}$ corresponds to the presence of an edge $X_i \to X_j$, $\alpha^{(\leftarrow)}_{i,j}$ to an edge $X_j \to X_i$, and $\alpha^{(\varnothing)}_{i,j}$ to no edge between $X_i$ and $X_j$.
This parameterization results in a total of $3 \times N \times (N-1)/2$ learnable parameters for controlling the dependency graph learning process, significantly reducing the training complexity compared to direct search methods.

For end-to-end differentiable training, we adopt the Gumbel-Softmax trick~\cite{gumbel1954statistical} to construct a $(N+1)$-node DAG based on these logits. We use Gumbel–Softmax rather than a conventional softmax because its temperature-controlled stochastic relaxation  encourages exploration and mitigates premature hard assignments.

Each logit vector is converted to a soft probability triple:
\begin{small}
\begin{equation}
\label{eq:edge_gumbel}
    \bigl[p_{i\to j},\,p_{j\to i},\,p_{\varnothing}\bigr]
    = \operatorname{GumbelSoftmax} \bigl(\boldsymbol {\alpha}_{i,j};\kappa\bigr),
\end{equation}
\end{small}
where $\kappa$ is the temperature, and retain only the dominant direction to simplify the graph structure:
\begin{small}
\begin{align}
\label{eq:edge}
    E_{i,j}&= \begin{cases}
    p_{i\to j}, & \text{if } p_{i\to j}\ge p_{j\to i} \text{ and } p_{i\to j} > p_{\varnothing}, \\
    0, & \text{otherwise},
    \end{cases} \\
    E_{j,i}&= \begin{cases}
    p_{j\to i}, & \text{if } p_{j\to i}> p_{i\to j} \text{ and } p_{j\to i} > p_{\varnothing}, \\
    0, & \text{otherwise}.
    \end{cases}
\end{align}
\end{small}
The resulting weighted adjacency matrix $\mathcal{E}\in [0,1]^{(N+1)\times(N+1)}$ thus defines the dependency graph for the feature space.

Although only one edge direction is forwarded (hard selection), the soft relaxation in Gumbel-Softmax preserves differentiability, so gradients update all three logits:
\begin{itemize}[leftmargin=*, nosep]
    \item If the selected edge direction ($E_{i,j}$ or $E_{j,i}$) proves beneficial for the task, its corresponding logit increases while the alternatives are suppressed.
    \item Conversely, if the selected edge is spurious, its logit decreases.
    \item If no true dependence exists between the two nodes, both $\alpha^{(\rightarrow)}_{i,j}$ and $\alpha^{(\leftarrow)}_{i,j}$ will diminish, ultimately causing $\alpha^{(\varnothing)}_{i,j}$ to increase, i.e., no edge.
\end{itemize}
This strategy yields a sparse, directed graph with minimal computational overhead, yet remains readily trainable.

\subsection{Recommendation-Coupled Graph Propagation}
\label{sec:RCGP}

To incorporate the learned dependency graph into the recommendation backbone, we treat each feature field as a node and propagate their embeddings over the graph. Specifically, the initial representation $\mathbf{h}^{(0)}_{i}$ of feature $X_i$ is set to its input embedding $\mathbf{x}_i \in \mathbb{R}^{d}$, while the special target node $X_{N+1}$ is initialized with a zero vector. The directed edge weights are derived from the learned adjacency $\mathcal{E}$ (Equation \ref{eq:edge}).
Using LightGCN~\cite{he2020lightgcn} for simplicity, the neighbor aggregation at the $\ell$-th layer is defined as:

We aim to naturally incorporate the learned dependency graph into the recommender, allowing the discovered dependencies among features to amplify those most beneficial for the prediction target. To achieve this, we utilize a general Graph Neural Network (GNN) framework to propagate information among features. Specifically, each feature field is treated as a node, with its embedding $\mathbf{x}_i\in \mathbb{R}^{d}$ serving as initial representation $\mathbf{h}^{(0)}_{i}$. The special target node $X_{N+1}$ can be initialized with a zero vector or the mean of all feature embeddings. The directed edge weights are derived from the learned adjacency $E_{i,j}$ (Equation \ref{eq:edge}). For simplicity and generality, we use LightGCN~\cite{he2020lightgcn}, and define the neighbor aggregation as:
\begin{small}
\begin{equation}
    \mathbf{h}^{(\ell+1)}_{j}=
   \sum_{i=1}^{N+1} \left(
   \frac{E_{i,j} \quad \mathbf{h}^{(\ell)}_{i} }{\sum_{k=1}^{N+1}E_{k,j}+ \varepsilon}\right), \quad
   0 \leq \ell < L,
\end{equation}
\end{small}
where $L$ denotes the number of GNN layers, and $\varepsilon$ is a small constant for numerical stability.
The aggregated embeddings $\mathbf{h}^{(\ell+1)}_{j}$ are then concatenated to form the final input representation $\mathbf{z}_{\text{input}}$, which is then fed into the backbone recommender:
\begin{small}
\begin{equation}
\label{eq:noselection_y}
\hat{y} = f(\mathbf{x}_1, \dots, \mathbf{x}_N;\, \mathcal{E}) = f_{\text{rec}}(\mathbf{z}_{\text{input}}).
\end{equation}
\end{small}

By propagating feature representations along the learned directed dependencies, RCGP enriches each feature with information from its structural neighborhood and makes the co-adapted representations formed during early optimization explicitly accessible across related fields. It further aggregates the propagated signals from relevant feature nodes at the target node, yielding a task-oriented representation of cross-feature interactions that is directly incorporated into the downstream recommender for prediction.

\subsection{Intervention-Guided Hierarchical Credit Reallocation}
\label{sec:IHCR}

In this section, we detail how to leverage the previously discovered inter-feature dependency structure to identify truly crucial informative features and prune those contributing only marginally to the recommendation task. Our core tool underpinning this process is casual-inspired \textit{counterfactual intervention}~\cite{pearl2009causality}. We begin with single-feature interventions to assess isolated credit scores, and extend them to dynamically selected feature subsets for capturing higher-order interactions. Furthermore, we reallocates this credit over the learned dependency graph, which then guide our final selection of features on which improved recommendation performance depends.

\subsubsection{Hierarchical Multi-Feature Intervention}

\paragraph{Unified Treatment Effect.}

To comprehensively evaluate a feature's credit contribution for downstream selection, we propose the \emph{Unified Treatment Effect} $\tau(X_i)$ from both individual and interaction-aware interventions.

We first measure how much the recommendation loss changes when $X_i$ is intervened on. Specifically, we set its input embedding to a counterfactual value $\mathbf{x}_i^{\ast}$ and block its incoming dependency edges. The conditional average treatment effect (CATE) of $X_i$ is then quantified as the loss difference before and after intervention:
\begin{small}
\begin{equation}
\label{eq:single_cate}
    \Delta \mathcal{L}_{\text{rec}}(do(X_i)) = \mathbb{E} \left[ \mathcal{L}_{\text{rec}}(y, \hat{y}_{do(i)}) - \mathcal{L}_{\text{rec}}(y, \hat{y})  \right],
\end{equation}
\end{small}
A larger positive $\Delta \mathcal{L}_{\text{rec}}(\text{do}(X_i))$ indicates a stronger credit contribution of $X_i$ to the target.

However, individual CATE fails to capture complex \emph{interaction effects} (e.g., synergy or redundancy) among features~\cite{yin2023feature}. For example, the joint credits on purchase probability from features like \texttt{promotional} and \texttt{affordable} may exceed the sum of their individual contributions. To address this, we simultaneously intervene on the currently selected feature subset $\mathcal{S} \subset \mathcal{X}$. The collective credit effect is:
\begin{small}
\begin{equation}
\label{eq:multi_cate}
    \Delta \mathcal{L}_{\text{rec}}(do(\mathcal{S}))  = \mathbb{E} \left[ \mathcal{L}_{\text{rec}}(y, \hat{y}_{do(\mathcal{S})}) - \mathcal{L}_{\text{rec}}(y, \hat{y}) \right].
\end{equation}
\end{small}
Unlike traditional statistical metrics like mutual information, our subset-level intervention directly measures how a dynamically selected feature subset affects downstream recommendation loss, providing a tractable and task-oriented signal for capturing higher-order feature interactions.

We then synthesize the insights from both individual and interactive effects as:
\begin{small}
\begin{equation}
\label{eq:nte}
\tau(X_i) = \frac{1}{2} \left( \underbrace{\Delta \mathcal{L}_{\text{rec}}(do(X_i))}_{\text{Individual effect}} + \underbrace{\frac{\Delta \mathcal{L}_{\text{rec}}(do(\mathcal{S}))}{|\mathcal{S}|}}_{\text{Interactive effect}} \right), X_i \in \mathcal{S}.
\end{equation}
\end{small}

\paragraph{Hierarchical Credit Allocation.}
\label{sec:allocation}

While the unified treatment effect estimates the overall contribution associated with each feature node, it aggregates both its own predictive contribution and the influence transmitted through downstream dependency paths. Using this nodal effect directly as selection credit can therefore reproduce the credit misattribution discussed in the Introduction. For example, consider
\begin{small}
\begin{center}
    \texttt{Brand} $\rightarrow$ \texttt{Category} $\rightarrow$ \texttt{Click},
    \quad \texttt{Brand} $\rightarrow$ \texttt{Click}.
\end{center}
\end{small}
The nodal effect of \texttt{Brand} includes both its direct contribution and the contribution mediated through \texttt{Category}. Assigning the full effect to \texttt{Brand} may preserve its early score advantage while under-crediting the more proximal \texttt{Category}. This motivates a structure-guided reallocation mechanism that redistributes nodal credit along learned dependency paths before feature selection.

To disentangle these effects and obtain a structure-aware attribution, we introduce a \emph{Hierarchical Credit Allocation} mechanism inspired by resource allocation~\cite{zhang2023knowledge}. We initialize each node with $R_i^{(0)}=\tau(X_i)$ and recursively propagate this effect resource to its downstream nodes according to edge weights, with a decay factor $\gamma$ for longer paths:
\begin{small}
\begin{equation}
\label{eq:allocation}
R^{(t+1)}_j = \sum_{i \in \text{pa}(j)} \frac{E_{i,j}}{\sum_{k\in \text{ch}(i)} E_{i,k}} \cdot \gamma \cdot R^{(t)}_i,
\end{equation}
\end{small}
where $\text{pa}(j)$ and $\text{ch}(i)$ denote the parent nodes of $j$ and child nodes of $i$, respectively.
This recursive propagation reallocates the nodal effects to downstream mediators along high-weight paths, enabling a more faithful and structure-aware estimation of each feature's true credit contribution.

\subsubsection{Credit Alignment of Selection Weights.}
\label{sec:align_select}

To ensure feature selection reflects the estimated credit contribution, we introduce a differentiable feature selection controller that regularizes its learned selection scores to align with the allocated credits.
Following \cite{wang2022autofield}, each feature $X_i$ is associated with a 2-dimensional logit vector $g_i\in\mathbb{R}^2$, representing the reject/select propensities. To enable differentiable training, we apply the Gumbel-Softmax function:
Following \cite{wang2022autofield}, each feature $X_i$ is associated with a two-dimensional logit vector $g_i\in\mathbb{R}^2$, representing its reject and select propensities. We apply Gumbel-Softmax to enable differentiable gating:
\begin{small}
\begin{align}
    \mathbf{p}_i &= \mathrm{GumbelSoftmax}(g_i,\kappa), \quad w_i = p_i^{(1)}, \label{eq:feature_gumbel} \\
    \hat{y} &= f_\mathrm{rec} \bigl( \mathbf{w} \circ \mathbf{z}_{\text{input}} \bigr),
    \quad
    \tilde{\mathbf{w}}=[w_1,\dots,w_N,1],
\end{align}
\end{small}
where $\kappa$ is the temperature, $p_i^{(1)}$ is the select probability of $X_i$, and $\circ$ denotes element-wise gating. The target node $Y=X_{N+1}$ is always retained.

To incorporate credit guidance, we treat the allocated credit $R^{(T)}_i$ as soft supervision, and align the normalized selection weight $\tilde{w}_i$ with with the normalized credits $\tilde{R}^{(T)}$:
\begin{small}
\begin{equation}
\label{eq:loss_align}
\mathcal{L}_{\text{align}} = \text{MSE}(\tilde{w}, \tilde{R}^{(T)}),
\end{equation}
\end{small}
This alignment encourages the selector to prioritize features with well-attributed credit scores on recommendation performance, ensuring that selection decisions are driven by interpretable insights rather than heuristic signals or simple correlations.

\subsection{Optimization Strategy}

The overall training objective combines the recommendation loss, graph regularization, and credit alignment loss:
\begin{small}
\begin{equation}
\label{eq:total_loss}
\mathcal{L}_{\text{total}}
= \mathcal{L}_{\text{rec}}
+ \lambda_{\text{graph}}\cdot\mathcal{L}_{\text{graph}}
+ \lambda_{\text{align}}\cdot\mathcal{L}_{\text{align}}.
\end{equation}
\end{small}
$\mathcal{L}_{\text{rec}}$ is the standard BCE loss for recommendation, $\mathcal{L}_{\text{graph}}$ regularizes the learned graph to be sparse and valid, and $\mathcal{L}_{\text{align}}$ aligns feature selection weights with the allocated credits (Equation~\ref{eq:loss_align}). $\lambda_{\text{graph}}$ and $\lambda_{\text{align}}$ are hyperparameters that balance the contribution of the structural and alignment terms.

\paragraph{Training Procedure.}
In the \textit{search} stage, we follow DARTS~\cite{liu2019darts, wang2022autofield} to perform alternating optimization of $\mathcal{L}_{\text{total}}$. The parameters of the recommendation backbone (including feature embeddings) are updated using training data, while the parameters related to dependency structure and feature selection are updated on the validation set. In the \textit{retraining} stage, we select the top-$K$ features according to the learned selection weights $w_i$, and retrain the recommendation model from scratch using only the selected features.

\section{Experiments}

We evaluate \shortname{} to answer four research questions:
(\textbf{RQ1}) How does it compare with baseline feature selection methods?
(\textbf{RQ2}) What is the contribution of each core component?
(\textbf{RQ3}) How sensitive is the model to key hyper-parameters?
(\textbf{RQ4}) How does the learned dependency graph help explain the selected feature subset and the associated credit reallocation?

\subsection{Experiment Setup}

\begin{table}[!t]
  \renewcommand\arraystretch{0.9}
  \centering
  \caption{Dataset statistics (1K = 1,000, $K$ = retained fields).}
  \setlength{\tabcolsep}{2.0pt}{
    \footnotesize
    \begin{tabular}{lrrrccc}
    \toprule
    \textbf{Dataset} & \multicolumn{1}{c}{\textbf{Train}} & \multicolumn{1}{c}{\textbf{Val.}} & \multicolumn{1}{c}{\textbf{Test}}  & \textbf{Pos. Rate} & \textbf{Feat.} & \textbf{$K$} \\
    \midrule
    \textbf{AliExpress-US} & 19,932K & 3,730K & 3,730K & 2.01\% & 80    & 60 \\
    \textbf{AliExpress-FR} & 18,213K & 4,411K & 4,411K & 1.64\% & 80    & 60 \\
    \textbf{AliCCP} & 16,118K & 8,059K & 8,059K & 0.04\% & 23    & 17 \\
    \textbf{MovieLens-1M} & 700K & 200K & 100K & 57.52\% & 9     & 6 \\
    \bottomrule
    \end{tabular}}%
  \label{tab:dataset}%
\end{table}%

\subsubsection{Datasets}
\label{sec:dataset}
We evaluate click-through-rate (CTR) prediction on four public datasets covering different feature and data regimes
. Dataset statistics are summarized in Table~\ref{tab:dataset}.

\subsubsection{Baselines}
We evaluate \shortname{} on five backbones: three standard CTR models, Wide\&Deep~\cite{cheng2016widedeep}, DCN~\cite{wang2017dcn}, and DeepFM~\cite{guo2017deepfm}, and two causal recommendation models, MACR~\cite{wei2021macr} and CAGED~\cite{que2025caged}. For each backbone, no\_selection means training with all features. We compare with three groups of feature-selection (FS) baselines:
(1) \textbf{Shallow FS}: Lasso~\cite{tibshirani1996lasso}, GBDT~\cite{friedman2001gbdt}, RandomForest (RF)~\cite{breiman2001rf}, and XGBoost~\cite{chen2016xgboost}; (2) \textbf{Neural and Sensitivity-based FS}: AutoField~\cite{wang2022autofield}, AdaFS~\cite{lin2022adafs}, LPFS~\cite{guo2022lpfs}, OptFS~\cite{lyu2023optfs}, SHARK~\cite{zhang2023shark}, and SFS~\cite{wang2023sfs}; and (3) \textbf{Causal and Reinforcement-Learning-based FS}: MMMB~\cite{tsamardinos2003mmmb}, MNMI-CFS~\cite{hu2025mnmi}, and MARLFS~\cite{liu2023marlfs}.

\subsubsection{Evaluation Metrics}

We report AUC  and LogLoss to evaluate CTR prediction accuracy, and NDCG@5/NDCG@10 to evaluate top-ranked quality. Following prior work~\cite{guo2017deepfm, song2019autoint, zhou2023hinet}, AUC is used as the primary metric, and an AUC improvement exceeding \underline{0.1\%} is considered statistically significant.

\begin{table*}[t]
  \centering
  \renewcommand{\arraystretch}{0.85}
  \caption{Results on all datasets with one classic CTR backbone (DeepFM) and one causal recommendation model (CAGED). AUC is the primary metric. Best and second-best results are marked with \textbf{bold} and \underline{underlined} text, respectively. $\ast$ denotes a result significantly better than the best baseline ($p \leq 0.05$, paired $t$-test). Results are averaged over five runs.}
  \setlength{\tabcolsep}{1pt}
  {
    \footnotesize
    \begin{tabular}{@{}cl|cc|cc|cccc|cccc@{}}
    \toprule
    \multicolumn{2}{c|}{\multirow{2}[4]{*}{\textbf{Methods}}} & \multicolumn{2}{c|}{\textbf{AliExpress-US}} & \multicolumn{2}{c|}{\textbf{AliExpress-FR}} & \multicolumn{4}{c|}{\textbf{AliCCP}} & \multicolumn{4}{c}{\textbf{MovieLens-1M}} \\
    \cmidrule(lr){3-4} \cmidrule(lr){5-6} \cmidrule(lr){7-10} \cmidrule(lr){11-14}
          &       & \textbf{AUC}$\uparrow$ & Loss$\downarrow$ & \textbf{AUC}$\uparrow$ & Loss$\downarrow$ & \textbf{AUC}$\uparrow$ & Loss$\downarrow$ & NDCG@5$\uparrow$ & NDCG@10$\uparrow$ & \textbf{AUC}$\uparrow$ & Loss$\downarrow$ & NDCG@5$\uparrow$ & NDCG@10$\uparrow$ \\
    \midrule
    \multirow{15}[2]{*}{\begin{sideways}DeepFM \end{sideways}} & no\_selection & 0.6671 & 0.1071 & 0.6955 & 0.1055 & 0.6231 & 0.1615 & 0.1679 & 0.1721 & 0.7919 & 0.5394 & 0.4077 & 0.4796 \\
          & LASSO & 0.6800 & 0.1047 & 0.6944 & 0.1056 & 0.6236 & 0.1613 & 0.1764 & 0.1802 & 0.8053 & 0.5262 & 0.4247 & 0.4962 \\
          & GBDT & 0.6940 & 0.1022 & 0.6987 & 0.1047 & 0.6242 & 0.1612 & \textbf{0.1774} & \textbf{0.1810} & \underline{0.8059} & \underline{0.5253} & \underline{0.4322} & \underline{0.5028} \\
          & RF & 0.6884 & 0.1015 & 0.7058 & 0.1022 & 0.6239 & 0.1613 & 0.1530 & 0.1591 & 0.7911 & 0.5402 & 0.4074 & 0.4811 \\
          & XGBoost & 0.6671 & 0.1073 & 0.6969 & 0.1052 & 0.6246 & \underline{0.1613} & 0.1524 & 0.1558 & 0.8046 & 0.5268 & 0.4245 & 0.4975 \\
    \cmidrule(lr){2-14}
          & AutoField & \underline{0.7233} & \underline{0.0981} & \underline{0.7385} & \underline{0.0987} & 0.6249 & 0.1615 & 0.1303 & 0.1343 & 0.7969 & 0.5347 & 0.4133 & 0.4864 \\
          & AdaFS & 0.6744 & 0.1056 & 0.6992 & 0.1044 & 0.6213 & 0.1615 & 0.0653 & 0.0694 & 0.7843 & 0.5488 & 0.3972 & 0.4704 \\
          & LPFS & 0.6610 & 0.1080 & 0.6973 & 0.1066 & \underline{0.6253} & 0.1699 & 0.1386 & 0.1468 & 0.7919 & 0.5394 & 0.4069 & 0.4785 \\
          & OptFS & 0.6792 & 0.1075 & 0.7193 & 0.1012 & 0.6083 & 0.1647 & 0.0697 & 0.1027 & 0.7465 & 0.5813 & 0.3955 & 0.4625 \\
          & SHARK & 0.6688 & 0.1073 & 0.6946 & 0.1056 & 0.6252 & 0.1615 & 0.0963 & 0.1004 & 0.8050 & 0.5266 & 0.4246 & 0.4966 \\
          & SFS & 0.6655 & 0.1075 & 0.6974 & 0.1049 & 0.6248 & 0.1614 & 0.1235 & 0.1284 & 0.7914 & 0.5401 & 0.4094 & 0.4836 \\
    \cmidrule(lr){2-14}
          & MMMB & 0.6671 & 0.1070 & 0.6949 & 0.1055 & 0.6231 & 0.1614 & 0.1682 & 0.1729 & 0.7911 & 0.5402 & 0.4074 & 0.4811 \\
          & MNMI-CFS & 0.6681 & 0.1066 & 0.6949 & 0.1056 & 0.6242 & 0.1614 & 0.1626 & 0.1671 & 0.7911 & 0.5402 & 0.4074 & 0.4811 \\
          & MARLFS & 0.6854 & 0.1033 & 0.7120 & 0.1026 & 0.6214 & 0.1615 & 0.1564 & 0.1598 & 0.7940 & 0.5376 & 0.4085 & 0.4822 \\
    \cmidrule(lr){2-14}
          & \textbf{\shortname{}} & \textbf{0.7260*} & \textbf{0.0975*} & \textbf{0.7434*} & \textbf{0.0971*} & \textbf{0.6278*} & \textbf{0.1612} & \underline{0.1769} & \underline{0.1809} & \textbf{0.8086*} & \textbf{0.5235*} & \textbf{0.4515*} & \textbf{0.5129*} \\
    \midrule
    \multirow{15}[2]{*}{\begin{sideways}CAGED \end{sideways}} & no\_selection & 0.7086 & 0.1004 & 0.7237 & 0.1007 & 0.6161 & 0.1624 & 0.0499 & 0.0527 & 0.7910 & 0.5414 & 0.4096 & 0.4829 \\
          & LASSO & 0.7074 & 0.0999 & 0.7222 & 0.1007 & 0.6164 & 0.1623 & 0.0485 & 0.0511 & 0.7958 & 0.5366 & 0.4142 & 0.4875 \\
          & GBDT & 0.7074 & 0.1004 & 0.7243 & 0.1002 & 0.6159 & 0.1622 & 0.0542 & 0.0568 & \underline{0.8043} & \underline{0.5275} & 0.4253 & \underline{0.4989} \\
          & RF & 0.7185 & 0.0976 & 0.7334 & 0.0990 & 0.6163 & 0.1626 & 0.0449 & 0.0477 & 0.7915 & 0.5408 & 0.4093 & 0.4839 \\
          & XGBoost & 0.7067 & 0.1007 & 0.7248 & 0.1002 & 0.6212 & 0.1619 & 0.0321 & 0.0356 & 0.8039 & 0.5277 & \textbf{0.4262} & 0.4973 \\
    \cmidrule(lr){2-14}
          & AutoField & \underline{0.7274} & \underline{0.0974} & \underline{0.7384} & \underline{0.0986} & 0.6159 & 0.1626 & 0.0480 & 0.0506 & 0.7913 & 0.5408 & 0.4115 & 0.4857 \\
          & AdaFS & 0.6917 & 0.1015 & 0.7168 & 0.1010 & 0.6174 & \underline{0.1618} & 0.0654 & 0.0678 & 0.7862 & 0.5474 & 0.4041 & 0.4774 \\
          & LPFS & 0.7068 & 0.0998 & 0.7222 & 0.1002 & \underline{0.6268} & 0.1625 & \textbf{0.0739} & \underline{0.0745} & 0.7914 & 0.5408 & 0.4099 & 0.4834 \\
          & OptFS & 0.7067 & 0.1007 & 0.7255 & 0.1002 & 0.6137 & 0.1630 & 0.0462 & 0.0433 & 0.6995 & 0.6168 & 0.3375 & 0.4089 \\
          & SHARK & 0.7074 & 0.1004 & 0.7249 & 0.1004 & 0.6210 & 0.1619 & 0.0500 & 0.0531 & 0.7959 & 0.5368 & 0.4108 & 0.4855 \\
          & SFS & 0.7047 & 0.1007 & 0.7237 & 0.1004 & 0.6162 & 0.1625 & 0.0439 & 0.0468 & 0.7914 & 0.5408 & 0.4090 & 0.4833 \\
    \cmidrule(lr){2-14}
          & MMMB & 0.7064 & 0.1011 & 0.7229 & 0.1004 & 0.6158 & 0.1621 & 0.0547 & 0.0569 & 0.7915 & 0.5408 & 0.4093 & 0.4839 \\
          & MNMI-CFS & 0.7073 & 0.1005 & 0.7231 & 0.1004 & 0.6165 & 0.1627 & 0.0438 & 0.0465 & 0.7915 & 0.5408 & 0.4093 & 0.4839 \\
          & MARLFS & 0.7064 & 0.1005 & 0.7210 & 0.1005 & 0.6169 & 0.1624 & 0.0434 & 0.0470 & 0.8040 & 0.5283 & 0.4240 & 0.4954 \\
    \cmidrule(lr){2-14}
          & \textbf{\shortname{}} & \textbf{0.7331*} & \textbf{0.0960*} & \textbf{0.7471*} & \textbf{0.0973*} & \textbf{0.6285*} & \textbf{0.1616*} & \underline{0.0718} & \textbf{0.0857*} & \textbf{0.8081*} & \textbf{0.5271*} & \underline{0.4261} & \textbf{0.5034*} \\
    \bottomrule
    \end{tabular}}%
  \label{tab:result}%
\end{table*}%
\subsection{Overall Performance (RQ1)}

Table~\ref{tab:result} reports the results with two representative backbones. We observe:

(1) \textbf{Consistent, significant superiority and backbone robustness.} Across all eight dataset-backbone settings, \shortname{} achieves the highest AUC and lowest log-loss (both significant at $p \le 0.05$). The full results in Appendix~\ref{app:full_results} (Table~\ref{tab:all-backbone-result}) confirm this AUC advantage across all five backbones. This validates \shortname{}'s ability to identify truly predictive features and remove redundant ones, independent of the underlying recommendation architecture.

(2) \textbf{Scalability across feature and data regimes.} \shortname{} exhibits stable optimal performance across varying data volumes and feature dimensions.
(i) In high-feature settings (AliExpress-US/FR, 80 fields), many existing methods struggle to select features in such high dimensionality, often resulting in performance degradation or stagnation compared to the \textit{no\_selection} baseline. In contrast, \shortname{} still improves AUC by an average of $5.2\%$ over \textit{no\_selection}, confirming its ability to filter out redundant features in high-dimensional space.
(ii) With a moderate feature space (AliCCP, 23 fields), most baselines perform well, yet \shortname{} still achieves the best results.
(iii) On MovieLens-1M (9 fields, limited data volume), several baselines fall below \textit{no\_selection}, whereas \shortname{} continues to assign accurate credit to crucial features.

(3) \textbf{Why existing selectors are unstable.} Among baselines, AutoField generally performs well but yet degrades on MovieLens-1M. Classical machine-learning-based methods such as Lasso and GBDT sometimes rank surprisingly high on small datasets, but lag on larger ones. We attribute this instability to their flat importance estimation: without modeling hierarchical dependencies, they cannot correctly evaluate the marginal effect of complex feature interactions, leading to either under- or over-pruning. By explicitly learning the feature dependency graph and hierarchically reallocating credit via causal-inspired interventions, \shortname{} effectively rectifies such credit misallocation, thereby achieving robust performance across varying data scales.

In summary, \shortname{} significantly improves predictive accuracy and remains robust to backbone choice, feature dimensionality, and data volume, underscoring the benefits of incorporating dependency structure into feature selection. The runtime analysis in Appendix~\ref{app:runtime} also shows that the dependency structure learner incurs negligible training overhead.

\begin{table}[!t]
  \centering
  \renewcommand{\arraystretch}{0.9}
  \caption{Component ablation on AliExpress-US. Best and second-best results are marked with \textbf{bold} and \underline{underlined} text, respectively.}
  \setlength{\tabcolsep}{1.5pt}
  {
    \footnotesize
    \begin{tabular}{l|cc|cc|cc}
    \toprule
    Variants & \multicolumn{2}{c|}{Wide\&Deep} & \multicolumn{2}{c|}{DCN} & \multicolumn{2}{c}{DeepFM} \\
\cmidrule(r){2-3} \cmidrule{4-5} \cmidrule(l){6-7}         & AUC$\uparrow$  & Loss$\downarrow$ & AUC$\uparrow$  & Loss$\downarrow$ & AUC$\uparrow$  & Loss$\downarrow$ \\
    \midrule
    w/o graph & 0.7286  & 0.0971  & 0.7126  & 0.0999  & 0.7233  & 0.0981  \\
    w/o RCGP & 0.7288  & 0.0970  & 0.7142  & 0.0993  & 0.7249  & 0.0978  \\
    w/o IHCR & 0.6867  & 0.1024  & 0.6649  & 0.1082  & 0.6731 & 0.1071  \\
    w/o Allocation & \underline{0.7293}  & \underline{0.0968}  & \underline{0.7149}  & \underline{0.0991}  & \underline{0.7254} & \underline{0.0977}  \\
    \textbf{CRAFT} & \textbf{0.7299 } & \textbf{0.0966 } & \textbf{0.7158 } & \textbf{0.0987 } & \textbf{0.7260 } & \textbf{0.0975 } \\
    \bottomrule
    \end{tabular}}%
  \label{tab:ablation}%
\end{table}%

\subsection{Ablation Study (RQ2)}

To quantify the contribution of each component in \shortname{}, we evaluate the following model variants:
\begin{itemize}[leftmargin=*,nosep]
\item \textbf{w/o graph} removes all dependency-graph modules, leaving only the feature selection controller (akin to AutoField-style field gating).
\item \textbf{w/o RCGP} replaces the LightGCN propagation with a weighted sum of parent node embeddings.
\item \textbf{w/o IHCR} disables the alignment between path-reallocated intervention credit and selection weights.
\item \textbf{w/o Allocation} removes the hierarchical credit allocation step.
\end{itemize}

As shown in Table~\ref{tab:ablation}, the full \shortname{} consistently achieves the best performance across all three backbones. Removing IHCR (\textbf{w/o IHCR}) causes the largest drop, decreasing AUC by $0.043$--$0.053$. This gap indicates that graph propagation alone is insufficient within the full architecture and that aligning the gates with path-reallocated intervention credit supplies an important field-level training signal. Removing the causal graph (\textbf{w/o graph}) also degrades performance, showing that explicit structural guidance contributes beyond score-only selection.

\begin{figure}[!t]
    \centering
    \begin{minipage}[t]{0.41\columnwidth}
        \centering
        \includegraphics[width=\linewidth, trim=0 0 0 0, clip]{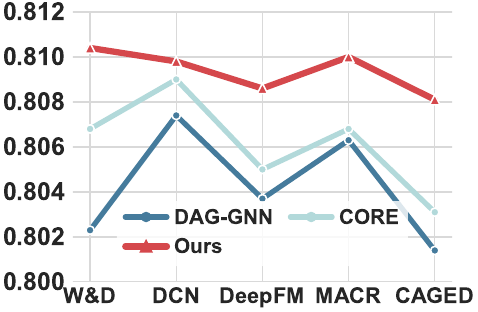}
        {\footnotesize (a) Graph-pipeline replacement.}
    \end{minipage}\hfill
    \begin{minipage}[t]{0.58\columnwidth}
        \centering
        \includegraphics[width=\linewidth, trim=7 7 13 10, clip]{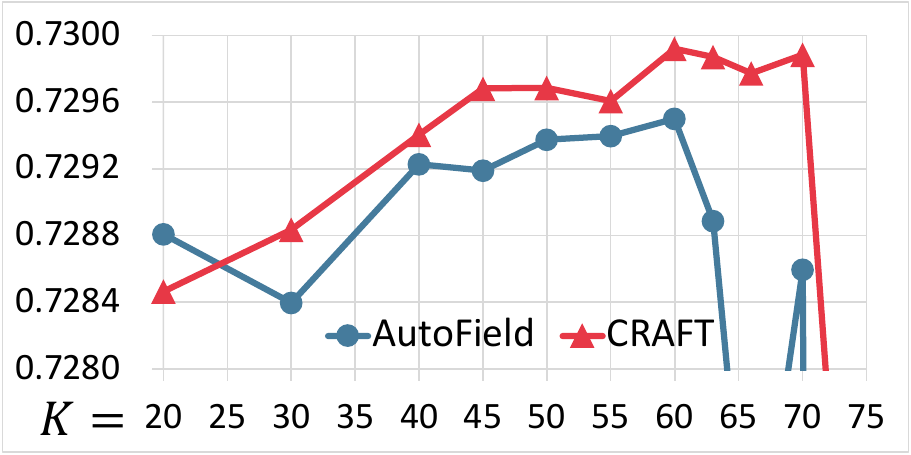}
        {\footnotesize (b) Feature-budget sensitivity.}
    \end{minipage}
    \caption{Graph-pipeline replacement and feature-budget sensitivity. (a) AUC across five backbones on MovieLens-1M. (b) AUC versus feature budget $K$ on AliExpress-US with Wide\&Deep.}
    \label{fig:hyper}
\end{figure}

To separate the contribution of our graph learning pipeline from the generic benefit of introducing a learned graph, we further evaluate two variants: DAG-GNN variant replaces DFSL and RCGP with a DAG-GNN-style pipeline, whereas the CORE variant replaces DFSL with a CORE-inspired DQN policy. As shown in Figure~\ref{fig:hyper}(a), our method achieves the highest AUC with all five backbones on MovieLens-1M, exceeding the DAG-GNN and CORE variants by $0.0052$ and $0.0032$ AUC on average, respectively, while requiring only $0.28\times$ the training time of the CORE variant. This indicates that our feature-selection-oriented DFSL/RCGP design is more effective and efficient for recommendation than directly plugging in generic dependency discovery modules. Table~\ref{tab:graph_replace} reports the full results for both variants.

\subsection{Hyper-parameter Analysis (RQ3)}
\label{sec:hyper}

We study the sensitivity of \shortname{} to the number of selected feature fields, $K$, on AliExpress-US with Wide\&Deep as the backbone. Figure~\ref{fig:hyper}(b) reports the AUC results, with AutoField included as a representative gate-based baseline.

\shortname{} achieves its best performance at $K=60$ and demonstrates superior and more stable performance than AutoField across nearly all feature budgets. Specifically, \shortname{} maintains an AUC above $0.7296$ for $K\in[45,70]$, whereas AutoField exhibits sharp drops around $K=63,66$. The instability of AutoField indicate greater sensitivity of its selected subset to $K$ in this setting. In contrast, by explicitly modeling the dependency structure, \shortname{} extract synergistic subsets and suppress noisy fields, ensuring robust performance as $K$ increases.

\subsection{Case Study (RQ4)}

\begin{figure}[!t]
    \centering
    \includegraphics[width=\linewidth]{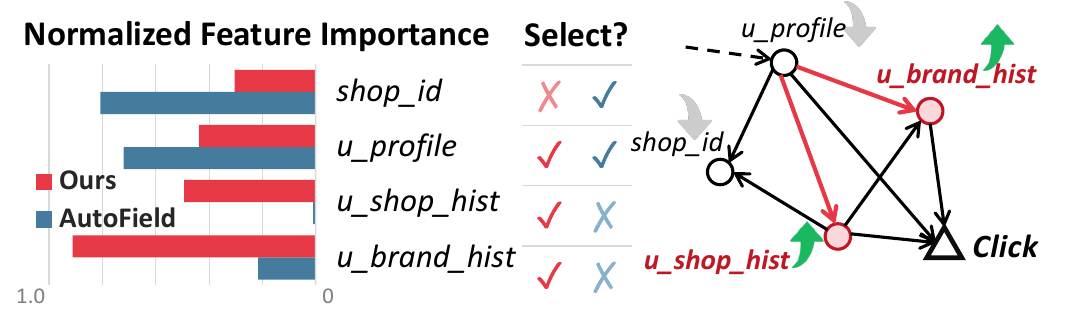}
    \caption{Comparison between \shortname{} and AutoField on the AliCCP, where \shortname{} highlights crucial features (\texttt{u\_brand\_hist}, \texttt{u\_shop\_hist}) and down-weights the redundant feature \texttt{shop\_id}.}
    \label{fig:case}
\end{figure}

We conduct a case study on the AliCCP dataset to examine the feature-level dependency graph learned by \shortname{} and compare it with the feature importance weights produced by the strong baseline AutoField. For clarity, we focus on several representative features as shown in Figure~\ref{fig:case}.

We observe that the user profile feature (\texttt{u\_profile}) has both a direct path,
\texttt{u\_profile} $\rightarrow$ \texttt{Click}, and two indirect paths, \texttt{u\_profile} $\rightarrow$ \texttt{u\_brand\_hist} $\rightarrow$ \texttt{Click} and \texttt{u\_profile} $\rightarrow$ \texttt{u\_shop\_hist} $\rightarrow$ \texttt{Click}. Due to \emph{structure blindness}, AutoField mis-attributes all these credits to the ancestor \texttt{u\_profile}. In contrast, \shortname{} uses a structure-guided credit reallocation mechanism to correctly identify \texttt{u\_brand\_hist} and \texttt{u\_shop\_hist} as informative features, thereby increasing their weights and reducing that of \texttt{u\_profile}.

Moreover, AutoField assigns an undeservedly high weight to \texttt{shop\_id}, likely because it shares common ancestors (\texttt{u\_profile}, \texttt{u\_shop\_hist}) with \texttt{Click}, resulting in a statistical spurious correlation. \shortname{} successfully recognizes and down-weights such redundant descendant nodes. Overall, this case study highlights the importance of modeling feature-level dependency structures for accurate and interpretable feature selection.

\section{Conclusion}

In this paper, we propose \shortname{}, a structure-aware feature selection framework designed to rectify credit misallocation in deep recommender systems.
Moving beyond the traditional score-only paradigm, \shortname{} explicitly models cross-feature dependencies in a differentiable manner, enabling the learned structure to receive task-oriented supervision through graph propagation.
Through DFSL, RCGP, and IHCR, it identifies substantial features while down-weighting structurally redundant ones.
Extensive experiments on four public datasets and five recommendation backbones demonstrate that \shortname{} significantly outperforms existing baselines.

\section*{Acknowledgments}
This research work is supported by the National Key Research and Development Program of China under Grant No. 2024YFF0729003, the National Natural Science Foundation of China under Grant No. 62176014, and the Fundamental Research Funds for the Central Universities.

\bibliography{ref}

\clearpage

\appendix
\let\addcontentsline\appendixAddContentsLine
\setcounter{tocdepth}{2}
\renewcommand{\contentsname}{Appendix Contents}
\pagestyle{plain}
\twocolumn[{%
  \begin{minipage}{\textwidth}
    \setlength{\parskip}{0.6em}
    \tableofcontents
    \bigskip
  \end{minipage}%
}]

\section{Detailed Related Work}
\label{app:rl}
\subsection{Feature Selection in Recommendation}
Feature selection identifies and retains only the most relevant features for recommender systems, aiming to improve both model performance and efficiency.
Traditional shallow methods, such as Lasso~\cite{tibshirani1996lasso}, GBDT~\cite{friedman2001gbdt}, and XGBoost~\cite{chen2016xgboost}, have been broadly applied in machine learning. However, they often struggle to scale effectively to large-scale, high-dimensional recommendation scenarios.
Recent work on deep recommender models introduces learnable gates to adaptively select informative features at either the field or value level~\cite{wang2022autofield,lin2022adafs,lyu2023optfs,guo2022lpfs}. For instance, AutoField~\cite{wang2022autofield} pioneered feature field selection by learning a two-dimensional probability vector for including or excluding each field. OptFS~\cite{lyu2023optfs} uses continuation training to select feature values and feature interactions. Beyond learnable gates, sensitivity-based methods, such as Permutation~\cite{fisher2019permutation}, SHARK~\cite{zhang2023shark}, and SFS~\cite{wang2023sfs}, assess feature importance by analyzing model gradients or output perturbations.
FairFS~\cite{wang2026fairfs} reduces feature selection biases with an aggregated loss-sensitivity strategy that addresses layer, baseline, and approximation biases.
More relevant to our work, MARLFS~\cite{liu2023marlfs} frames feature selection as a multi-agent reinforcement learning problem and leverages GCNs to learn meta-embeddings of feature fields. Its agent-based subset search repeatedly evaluates candidate selections, making optimization costly as the number of fields grows.

Most existing methods model feature interactions only implicitly. They are therefore susceptible to features that exhibit target correlation at an early stage, which can lead to local optima and make structurally redundant features difficult to remove. Other methods perform explicit subset search, but repeated trial and error makes them inefficient. \shortname{} learns a cross-feature dependency graph and uses it to reallocate credit among features, preventing importance-score misattribution caused by early advantages and alleviating structural redundancy.

\subsection{Causal Discovery}
Since \shortname{} learns a dependency graph among features, its formulation resembles causal discovery. We therefore review related work on causal discovery.
Causal discovery aims to infer causal structures, typically represented as a directed acyclic graph (DAG), from observational data~\cite{pearl2009causality,luo2024survey}.
Traditional methods are primarily categorized into two types~\cite{upadhyaya2023scalable}. Constraint-based methods~\cite{spirtes1991pc,spirtes2001causation,le2016fastPC} infer causal graphs by testing for conditional independencies in the data, but suffer from limited scalability in high-dimensional settings. Score-based methods~\cite{chickering2015selective,chickering2020statistically,lorch2021dibs} define a scoring function to evaluate how well a given graph structure fits the data. This approach reframes the NP-hard problem of causal structure discovery~\cite{chickering1996learning} as an optimization task, which aligns naturally with recent deep learning frameworks and has therefore received widespread research interest.
For example, GFlowNet-based methods, such as DAG-GFlowNet~\cite{deleu2022DAGGFlowNet} and VB-GFlowNet~\cite{nishikawa2022VBGFlowNet}, learn to sample valid causal graphs from a Bayesian posterior through an objective-driven process similar to reinforcement learning~\cite{manta2023gflownets,sauter2024core}. DrBO~\cite{duong2025DrBO} leverages Bayesian optimization (BO) to quantify uncertainty in DAG scores, enabling efficient screening of candidate graphs. However, BO-based graph search remains difficult to integrate into large-scale, end-to-end recommender training because repeated structure evaluation is costly.

Causal discovery aims to identify real-world causal relations among variables, typically using criteria based on information entropy or independence. However, causal relations do not necessarily improve recommendation performance. \shortname{} therefore adopts lightweight, differentiable structure learning to support feature selection. Its pairwise relation variables are optimized with the recommendation objective, producing a feature dependency graph coupled with the downstream recommendation task for credit correction. Identifying causal relations among features is not the objective of this work.

\subsection{Robust Feature Selection}

Robust feature selection concerns whether feature preferences remain reliable under a specified source of variation. Nogueira et al.~\cite{nogueira2017stability} provide a chance-corrected measure of selection stability across perturbed runs. Hamer and Dupont~\cite{hamer2021importance} extend stability measurement with model-based importance and analyze its behavior for highly correlated feature groups. These metrics diagnose inconsistent selections but do not prevent them. Stability selection aggregates results from repeated subsamples, and its trimmed variant~\cite{werner2023trimming} removes poorly performing fits to reduce sensitivity to contaminated data. This protection is tied to resampling and requires training the base selector many times.

Deep selectors address other sources of unreliable importance. SSEFS~\cite{lee2022selfsupervision} uses unlabeled samples and correlated gates to improve feature selection when labels are scarce. MvFS~\cite{lee2023mvfs} trains multiple views to reduce bias toward frequent data patterns in recommendation. FairFS~\cite{wang2026fairfs} corrects biases in loss-sensitivity estimation, while ERASE~\cite{jia2024erase} benchmarks selector performance across datasets, backbones, and feature budgets.

This work focuses on early-score lock-in in feature selection, where features favored during early optimization become difficult to displace. This issue has received limited attention in prior robust feature-selection studies. \shortname{} learns a dependency graph among features and uses it to reallocate credit among them, thereby correcting this lock-in.

\section{Method Details}

\subsection{Hierarchical Multi-Feature Intervention}

\paragraph{Single–feature intervention.}

Inspired by counterfactual intervention~\cite{luo2024survey}, we ask how the recommendation objective changes when a feature field $X_i$ is removed from the model's forward computation. Specifically, we (i) set $X_i$'s input embedding to a counterfactual value $\mathbf{x}_i^{\ast}$ (e.g., a zero vector or a global average embedding), and (ii) block its incoming edges in the learned dependency graph. This causal-inspired model perturbation yields the intervened prediction $\hat{y}_{do(i)}$:

\begin{small}
\begin{equation}
\label{appeq:doi}
    \hat{y}_{\text{do}(i)} = f \bigl(
      \mathbf{x}_1,\, \dots,\, \mathbf{x}_{i-1},\, \mathbf{x}^{\ast}_i,\, \mathbf{x}_{i+1},\, \dots,\, \mathbf{x}_N;\,
      \mathcal{E}^{\setminus \text{pa}(i)}
    \bigr),
\end{equation}
\end{small}
where $\mathcal{E}^{\setminus \text{pa}(i)}$ is the adjacency after zeroing all edges pointing to $X_i$, i.e., removing its parents $\text{pa}(i)$. Inspired by causal intervention, we quantify the CATE of $X_i$ as the expected change in recommendation loss under the structured intervention defined above. This causal-inspired CATE serves as the individual feature credit that measures the trained recommender's response to perturbing $X_i$ under the learned dependency structure.

\begin{small}
\begin{align}
\label{appeq:single_cate}
    \Delta \mathcal{L}_{\text{rec}}(do(X_i)) & = \mathbb{E}_{(\mathbf{x}, y) \sim \mathcal{D}} \left[ \mathcal{L}_{\text{rec}}(y, \hat{y}_{do(i)}) - \mathcal{L}_{\text{rec}}(y, \hat{y})  \right],
\end{align}
\end{small}
where $\mathcal{D}$ represents the data distribution. In practice, we approximate this expectation with a sample mean over the current mini-batch. A larger positive $\Delta \mathcal{L}_{\text{rec}}(do(X_i))$ indicates that perturbing $X_i$ causes a larger increase in recommendation loss, and therefore assigns the field greater task-oriented intervention credit. This quantity measures model reliance under the specified perturbation; it is not an identified effect in the data-generating process.

\paragraph{Multi-feature intervention for interaction effects.}

While this single-feature intervention quantifies individual feature importance, it is insufficient to capture complex \emph{interaction effects} (e.g., synergy or redundancy) among features~\cite{yin2023feature}. For example, the joint effect on purchase probability from features like \texttt{promotional} and \texttt{affordable} may exceed the sum of their individual contributions. To account for such feature interactions, we design a Multi-Feature Intervention mechanism. This involves simultaneously intervening on a subset of features, $\mathcal{S} \subset \mathcal{X}$, typically corresponding to those currently selected during the learning process:
\begin{small}
\begin{equation}
\label{appeq:doS}
    \hat{y}_{\text{do}(\mathcal S)} = f \bigl(
      \mathbf{x}_{\setminus \mathcal{S}},\, \mathbf{x}_{\mathcal{S}}^{\ast};\,
      \mathcal{E}^{\setminus \bigcup_{X_j \in \mathcal{S}} \text{pa}(j)}
    \bigr),
\end{equation}
\end{small}
where $\mathbf{x}_{\setminus \mathcal{S}}$ represents the original embeddings for features not in $\mathcal{S}$, and $\mathbf{x}_{\mathcal{S}}^{\ast}$ represents the counterfactual embeddings for all features within $\mathcal{S}$. The collective contributions is then measured by:

\begin{small}
\begin{equation}
\label{appeq:multi_cate}
    \Delta \mathcal{L}_{\text{rec}}(do(\mathcal{S}))  = \mathbb{E}_{(\mathbf{x}, y) \sim \mathcal{D}} \left[ \mathcal{L}_{\text{rec}}(y, \hat{y}_{do(\mathcal{S})}) - \mathcal{L}_{\text{rec}}(y, \hat{y}) \right].
\end{equation}
\end{small}
This intervention-inspired approach is fundamentally more powerful than traditional interaction-measure metrics like mutual information~\cite{yin2023feature}. Instead of relying on statistical correlations in the data distribution, it provides a more outcome-oriented and "look-ahead" perspective, directly measuring the impact on model performance. Furthermore, while conventional methods are constrained to pairwise interactions due to combinatorial complexity, our adaptive strategy intervenes on dynamically selected subsets $\mathcal{S}$, enabling tractable and context-aware estimation of higher-order interactions relevant to the current selection.

\paragraph{Unified Treatment Effect.}
\label{app:nodal}
To combine the individual and subset-level interactive signals, we define a \emph{Unified Treatment Effect} $\tau(X_i)$, which serves as unified intervention-derived credit:

\begin{small}
\begin{equation}
\label{appeq:nte}
\tau(X_i) = \frac{1}{2} \left( \underbrace{\Delta \mathcal{L}_{\text{rec}}(do(X_i))}_{\text{Individual effect}} + \underbrace{\frac{\Delta \mathcal{L}_{\text{rec}}(do(\mathcal{S}))}{|\mathcal{S}|}}_{\text{Interactive effect}} \right),
\end{equation}
\end{small}
where $X_i \in \mathcal{S}$. If $X_i \notin \mathcal{S}$, we simply set $\tau(X_i) = \Delta \mathcal{L}_{\text{rec}}(do(X_i))$.

\paragraph{Hierarchical Credit Allocation.}
\label{app:allocation}
The unified treatment effect is a nodal credit: it can include predictive signal associated with both the feature itself and information transmitted through downstream dependency paths. Using it directly for feature selection can therefore preserve credit misattribution. For example, consider predicting a user's click on a high-end sneaker with \texttt{Brand} (e.g., "Nike") and \texttt{Category} (e.g., "Running Shoes"). A learned dependency path may be

\begin{small}
\begin{center}
    \texttt{Brand} $\rightarrow$ \texttt{Category} $\rightarrow$ \texttt{Click}, with \texttt{Brand} $\rightarrow$ \texttt{Click}.
\end{center}
\end{small}
The upstream \texttt{Brand} node can receive high intervention credit because its representation carries information that is also useful through \texttt{Category}. Assigning the full nodal credit to \texttt{Brand} may under-credit the downstream informative node \texttt{Category}. We therefore introduce \emph{Hierarchical Credit Allocation}, inspired by resource-allocation algorithms~\cite{lin2015ra,zhang2023knowledge}. We initialize each node with the credit resource $R_i^{(0)}=\tau(X_i)$ and propagate it along downstream dependency edges for $T$ steps. At each step, credit is distributed to successor nodes in proportion to the learned edge weights, with a decay factor $\gamma$ for longer paths:

\begin{small}
\begin{equation}
\label{appeq:allocation}
\begin{aligned}
R^{(t+1)}_j
&= \sum_{i \in \text{pa}(j)}
\frac{E_{i,j}}{\sum_{k\in \text{ch}(i)} E_{i,k}}
\cdot \gamma \cdot R^{(t)}_i, \\
&\quad \text{for } t=0, \dots, T-1,
\end{aligned}
\end{equation}
\end{small}
where $\text{pa}(j)$ and $\text{ch}(i)$ denote the parent and child (successor) nodes in the dependency graph. This recursive propagation reallocates nodal credit toward downstream informative nodes along high-weight dependency paths, yielding structure-adjusted credit for feature selection.

\subsection{Credit Alignment of Selection Weights}
\label{app:align_select}

To turn the allocated credits into a field-level correction signal, we introduce a differentiable feature selection controller that aligns its learned selection scores with the structure-adjusted credits.
Specifically, following \cite{wang2022autofield}, we parameterize a 2-dimensional logit vector $g_i \in \mathbb{R}^2$ for each feature $X_i$, where $g_i^{(0)}$ and $g_i^{(1)}$ represent the propensities to reject or select the feature, respectively. To enable differentiable training, we apply the Gumbel-Softmax function to these logits:

\begin{small}
\begin{equation}
\label{appeq:feature_gumbel}
\mathbf{p}_i = \text{GumbelSoftmax}(g_i, \kappa), \quad w_i = \mathbf{p}_i[1],
\end{equation}
\end{small}
where $\kappa$ is a temperature parameter and $w_i\in(0,1)$ denotes the final "select" probability for feature $X_i$ in the search stage. These weights are used to rescale the corresponding embeddings before feeding into the recommendation model. The prediction $\hat{y}$ in Equation \ref{eq:noselection_y} is thus modified as:
\begin{small}
\begin{equation}
\begin{aligned}
    \hat{y}
    &= f_{rec} \bigl( \mathbf{w} \circ \mathbf{z}_{\text{input}} \bigr) \\
    &= f_{rec} \bigl(
    [w_1 \cdot \mathbf{h}^L_1; \dots;
    w_N \cdot \mathbf{h}^L_N;
    1 \cdot \mathbf{h}^L_{N+1}]
    \bigr),
\end{aligned}
\end{equation}
\end{small}
where $\circ$ denotes element-wise gating, and the target node is always retained, yielding the full gate vector $\tilde{\mathbf{w}}=[w_1,\dots,w_N,1]$.

We treat the allocated credit $R^{(T)}_i$ as soft supervision and align the normalized feature-field slice $\tilde{\mathbf{w}}_{1:N}$, which excludes the final target-node entry, with the normalized allocated credit vector $\tilde{\mathbf{R}}^{(T)}$. The alignment loss is defined as Mean Squared Error (MSE):

\begin{small}
\begin{equation}
\label{appeq:loss_align}
\begin{aligned}
\mathcal{L}_{\text{align}}
&= \text{MSE}(\tilde{\mathbf{w}}_{1:N}, \tilde{\mathbf{R}}^{(T)}) \\
&= \frac{1}{N} \sum_{i=1}^N
\left(
\frac{w_i}{\sum_{j=1}^N w_j + \varepsilon}
-
\frac{R^{(T)}_i}{\sum_{j=1}^N R^{(T)}_j + \varepsilon}
\right)^2,
\end{aligned}
\end{equation}
\end{small}
where $\varepsilon$ is a small constant for numerical stability. This objective guides the gates toward path-reallocated, intervention-derived credit, complementing the global recommendation loss with an explicit field-level credit-correction signal.

\subsection{Optimization Loss Component}
\label{app:loss}

\paragraph{Recommendation Loss.} $\mathcal{L}_{\text{rec}}$ is the primary task loss. We focus on the click-through rate (CTR) task and use the standard Binary Cross-Entropy (BCE) loss between the model's predictions $\hat{y}$ and the ground-truth labels $y$.

\paragraph{Graph Structure Constraint.}
To encourage a valid and interpretable dependency structure, we define the graph regularization loss $\mathcal{L}_{\text{graph}}$ as a weighted sum of five terms derived from the edge matrix $\mathcal{E}$:
\begin{enumerate}[label=(\arabic*), leftmargin=*]
    \item {Acyclicity Penalty}: enforces the directed acyclic property of the graph, adapted from the NoTEARS constraint~\cite{zheng2018dags};
    \item {Sparsity Penalty}: encourages low in- and out-degrees for feature nodes to avoid overfitting;
    \item {Connectivity Penalty}: encourages feature nodes that are connected from the target under the implemented directed-connectivity constraint;
    \item {Prior Knowledge Penalty}: penalizes edge weights that deviate from domain-informed priors (disabled if no prior is provided);
    \item {Self-Loop Penalty}: discourages trivial self-cycles.
\end{enumerate}
This formulation constrains the edge matrix $\mathcal{E}$ in a differentiable manner, regularizing it toward a valid, sparse directed dependency structure with minimal additional complexity. When available, human priors provide an interpretable interface for regularizing dependency-structure learning.

\paragraph{Feature Selection Alignment Regularization.} Equation~\ref{eq:loss_align} shows that $\mathcal{L}_{\text{align}}$ guides the feature-selection gates toward structure-reallocated, intervention-derived credit.

\section{Detailed Experimental Setup}
\subsection{Datasets and Preprocessing}
\label{app:dataset}
We focus on the click–through-rate (CTR) prediction task and conduct experiments on four public benchmarks that are widely adopted for feature-selection research in deep recommendation systems. Statistics of the processed datasets are reported in Table~\ref{tab:dataset}.
\begin{itemize}[leftmargin=*]
    \item \textbf{AliExpress-US} and \textbf{AliExpress-FR.} These two subsets are extracted from the AliExpress Searching System Dataset\footnote{\url{https://tianchi.aliyun.com/dataset/74690}}, which contains user impression, click, and purchase logs across various countries and provides $80$ feature fields~\cite{peng2020improving}. Without loss of generality, we select data from America and France, denoted as AliExpress-US and AliExpress-FR, respectively. We treat both \emph{click} and \emph{purchase} events as positive interactions ($y=1$), and impressions as negative samples~\cite{lyu2022optembed, liu2024multifs}. Following the original split, we retain the training set and equally divide the remaining data into validation and test sets.
    \item \textbf{AliCCP.} AliCCP\footnote{\url{https://tianchi.aliyun.com/dataset/408}} is collected from the Mobile Taobao recommender system and contains traffic logs from three scenarios, comprising $23$ feature fields. We preprocess the dataset following~\cite{ma2018esmm}, keep the original training set while dividing the test part equally into validation and test sets. As the full dataset contains more than 85 million interactions, we adopt only the first scenario (about 32 million interactions) to keep the computational cost of baseline methods manageable while still preserving large-scale characteristics.
    \item \textbf{MovieLens-1M.} MovieLens-1M\footnote{\url{https://grouplens.org/datasets/movielens/1m/}} is a classic movie benchmark in recommender systems and provides $9$ feature fields.  Its limited feature space poses a challenging setting for feature-selection algorithms. We follow ~\cite{jia2024erase} to divide the dataset into training, validation, and test sets with a 7:2:1 ratio.
\end{itemize}

\subsection{Baselines}
\label{app:baselines}
We evaluate \shortname{} under multiple recommender backbones, including three widely used CTR prediction models, \textbf{Wide\&Deep}~\cite{cheng2016widedeep}, \textbf{DCN}~\cite{wang2017dcn}, and \textbf{DeepFM}~\cite{guo2017deepfm}, as well as two recent causal recommendation models, \textbf{MACR}~\cite{wei2021macr} and \textbf{CAGED}~\cite{que2025caged}.

For each backbone, \textbf{no\_selection} denotes training with the full feature set without any feature-selection mechanism. The compared feature-selection baselines fall into three groups~\cite{jia2024erase}:
\begin{itemize}[leftmargin=*]
\item \textbf{Shallow Feature Selection.}
      Classical machine-learning methods widely used for feature selection:
      \textbf{Lasso}~\cite{tibshirani1996lasso}, \textbf{GBDT}~\cite{friedman2001gbdt}, \textbf{RandomForest (RF)}~\cite{breiman2001rf}, and \textbf{XGBoost}~\cite{chen2016xgboost}.

\item \textbf{Neural and Sensitivity-based Feature Selection.}
      Neural gate-based selectors parameterize feature selection with trainable controllers, gates, or sparsity-inducing scores, and optimize these variables around the recommender objective. They operate at either the field level, including \textbf{AutoField}~\cite{wang2022autofield}, \textbf{AdaFS}~\cite{lin2022adafs}, and \textbf{LPFS}~\cite{guo2022lpfs}, or the feature-value level, including \textbf{OptFS}~\cite{lyu2023optfs}. Sensitivity-based selectors rank features using gradient-derived scores or prediction changes under perturbation, including \textbf{SHARK}~\cite{zhang2023shark} and \textbf{SFS}~\cite{wang2023sfs}.

\item \textbf{Causal and Reinforcement-learning-based Feature Selection.}
      This group includes causal and reinforcement-learning-based selectors. \textbf{MMMB}~\cite{tsamardinos2003mmmb} is a classic Markov-blanket-based causal feature-selection method built on conditional-independence tests. \textbf{MNMI-CFS}~\cite{hu2025mnmi} selects causal features by maximizing neighbourhood mutual information. \textbf{MARLFS}~\cite{liu2023marlfs} formulates feature selection as a multi-agent reinforcement learning problem.
\end{itemize}

\subsection{Implementation}
\label{app:implement}

Unless otherwise specified, we keep the hyper-parameter settings identical across all baselines to ensure a fair comparison. We set the embedding dimension to $8$, batch size to $4096$, and $L_2$ regularization weight to $10^{-7}$. The backbone MLP comprises two fully-connected layers of sizes $[32, 16]$ with a dropout rate of $0.2$. Learning rates are chosen via grid search over \{1e-3, 3e-4, 1e-4, 3e-5, 1e-5\}.  All models are trained with the Adam optimizer, Batch Normalization on MLP outputs, and Xavier weight initialization. The number of retained features $K$ is chosen following the settings in~\cite{jia2024erase,liu2024multifs} and kept identical for all models on the same dataset (see Table~\ref{tab:dataset}).

For \shortname{}, as introduced in Sections~\ref{sec:DFSL} and~\ref{sec:align_select}, we apply Gumbel-Softmax to enable differentiable hard selection for both graph edge direction learning and feature selection weights. The temperature parameter $\kappa$ (Equations \ref{eq:edge_gumbel} and \ref{eq:feature_gumbel}) is annealed by $\kappa = \max\bigl(0.01,\;1.0\times0.999^t\bigr)$, where $t$ is the training step. The decay factor $\gamma$ in the credit-allocation module (Eq.~\ref{eq:allocation}) is set to $0.8$.  The LightGCN in Section~\ref{sec:RCGP} uses $L{=}2$ propagation layers with a residual ratio of $0.3$ and a dropout rate of $0.1$. The loss balance coefficients $\lambda_{\text{graph}}$ and $\lambda_{\text{align}}$ are tuned from $0.001, 0.003, 0.01, 0.03, 0.1$.

\begin{figure}[!t]
  \centering
  \includegraphics[width=\linewidth]{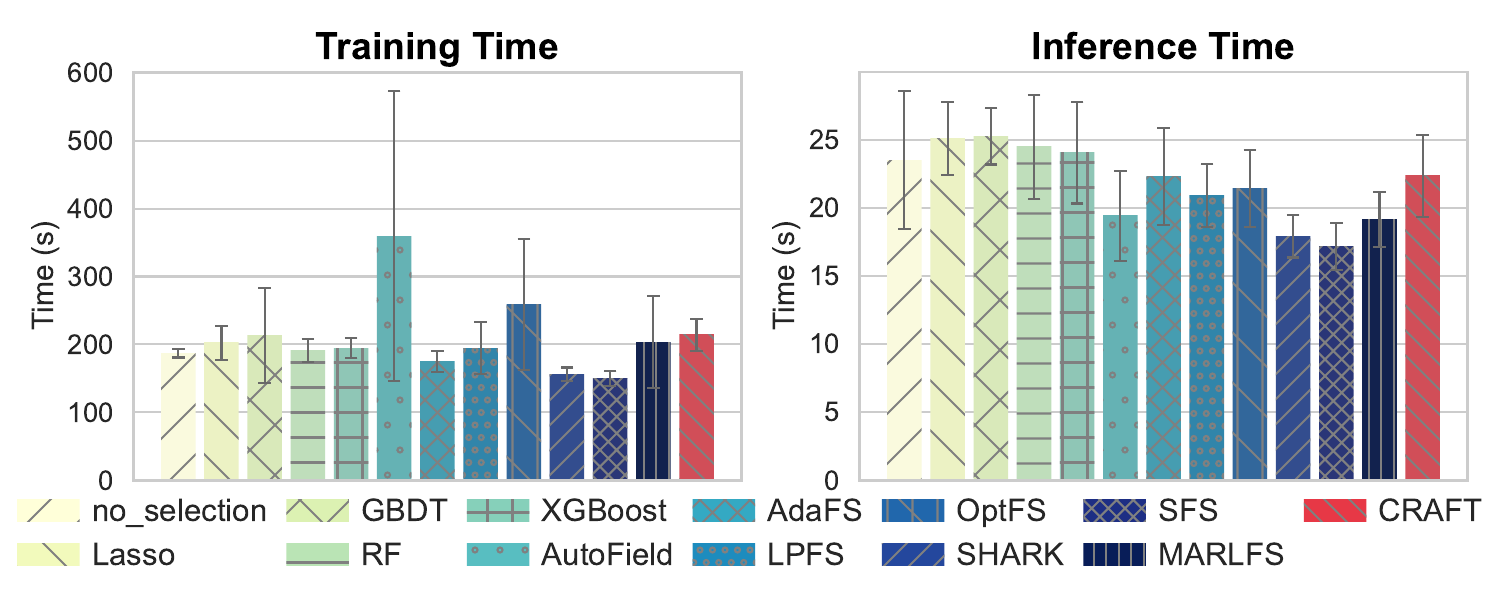}
  \caption{Average training (left) and inference (right) time in seconds on AliExpress-US, with standard-error bars. \shortname{} matches the runtime of representative feature-selection baselines despite learning a feature dependency graph.}
  \label{fig:complexity}
\end{figure}

\section{Detailed Overall Performance}
\label{app:full_results}
Table~\ref{tab:all-backbone-result} reports the complete CTR prediction results for \shortname{} and all baselines across all four datasets and five recommender backbones.

\begin{table*}[p]
  \setlength{\aboverulesep}{0.5pt}
  \setlength{\belowrulesep}{0.5pt}
  \centering
  \renewcommand{\arraystretch}{0.75}
  \caption{Means over five runs. AUC is the primary metric. \textbf{Bold} (dark) and \underline{underlining} (light) mark the best and second-best results. $*$ denotes a significant gain over the runner-up (paired $t$-test, $p \leq 0.05$).}
  \setlength{\tabcolsep}{2.5pt}
  {
    \fontsize{8}{9}\selectfont
    \begin{tabular}{@{}cl|cc|cc|cccc|cccc@{}}
    \toprule
    \multicolumn{2}{c|}{\multirow{2}[4]{*}{\textbf{Methods}}} & \multicolumn{2}{c|}{\textbf{AliExpress-US}} & \multicolumn{2}{c|}{\textbf{AliExpress-FR}} & \multicolumn{4}{c|}{\textbf{AliCCP}} & \multicolumn{4}{c}{\textbf{MovieLens-1M}} \\
    \cmidrule(lr){3-4} \cmidrule(lr){5-6} \cmidrule(lr){7-10} \cmidrule(lr){11-14}
          &       & \textbf{AUC}$\uparrow$ & Loss$\downarrow$ & \textbf{AUC}$\uparrow$ & Loss$\downarrow$ & \textbf{AUC}$\uparrow$ & Loss$\downarrow$ & NDCG@5$\uparrow$ & NDCG@10$\uparrow$ & \textbf{AUC}$\uparrow$ & Loss$\downarrow$ & NDCG@5$\uparrow$ & NDCG@10$\uparrow$ \\
    \midrule
    \multirow{15}[2]{*}{\begin{sideways}Wide\&Deep\end{sideways}} & no\_selection & 0.6705 & 0.1070 & 0.6977 & 0.1051 & 0.6274 & \cellcolor{second}\underline{0.1612} & 0.1001 & 0.1051 & 0.7920 & 0.5393 & 0.4064 & 0.4793 \\
          & LASSO & 0.6771 & 0.1050 & 0.6931 & 0.1059 & 0.6271 & 0.1614 & 0.0692 & 0.0734 & 0.8067 & 0.5243 & 0.4288 & 0.4983 \\
          & GBDT & 0.6941 & 0.1023 & 0.6998 & 0.1048 & 0.6266 & 0.1614 & 0.0905 & 0.0947 & 0.8065 & 0.5248 & \cellcolor{second}\underline{0.4292} & \cellcolor{second}\underline{0.5010} \\
          & RF & 0.6865 & 0.1018 & 0.7059 & 0.1023 & 0.6270 & 0.1614 & 0.0999 & 0.1042 & 0.7910 & 0.5403 & 0.4077 & 0.4803 \\
          & XGBoost & 0.6706 & 0.1065 & 0.6965 & 0.1054 & \cellcolor{second}\underline{0.6276} & 0.1614 & 0.0712 & 0.0773 & 0.8062 & 0.5251 & 0.4282 & 0.5007 \\
    \cmidrule(lr){2-14}
          & AutoField & \cellcolor{second}\underline{0.7286} & \cellcolor{second}\underline{0.0971} & \cellcolor{second}\underline{0.7415} & \cellcolor{second}\underline{0.0984} & 0.6253 & 0.1614 & \cellcolor{second}\underline{0.1208} & \cellcolor{second}\underline{0.1546} & 0.7954 & 0.5359 & 0.4114 & 0.4834 \\
          & AdaFS & 0.6760 & 0.1053 & 0.6980 & 0.1040 & 0.6230 & 0.1614 & 0.0606 & 0.0647 & 0.7857 & 0.5471 & 0.4002 & 0.4733 \\
          & LPFS & 0.6673 & 0.1057 & 0.6968 & 0.1049 & 0.6266 & 0.1645 & 0.0782 & 0.0819 & 0.7921 & 0.5392 & 0.4076 & 0.4811 \\
          & OptFS & 0.6904 & 0.1034 & 0.7214 & 0.1014 & 0.6229 & 0.1621 & 0.0774 & 0.1122 & 0.7490 & 0.5793 & 0.4014 & 0.4657 \\
          & SHARK & 0.6653 & 0.1073 & 0.6954 & 0.1054 & 0.6274 & 0.1614 & 0.0739 & 0.0797 & \cellcolor{second}\underline{0.8073} & \cellcolor{second}\underline{0.5239} & \cellcolor{best}\textbf{0.4326} & \cellcolor{best}\textbf{0.5031} \\
          & SFS & 0.6711 & 0.1064 & 0.6928 & 0.1057 & 0.6266 & 0.1616 & 0.0809 & 0.0874 & 0.7913 & 0.5399 & 0.4035 & 0.4786 \\
    \cmidrule(lr){2-14}
          & MMMB & 0.6658 & 0.1074 & 0.6935 & 0.1060 & 0.6271 & 0.1615 & 0.0796 & 0.0845 & 0.7910 & 0.5403 & 0.4077 & 0.4803 \\
          & MNMI-CFS & 0.6717 & 0.1062 & 0.6932 & 0.1061 & 0.6270 & 0.1613 & 0.0757 & 0.0811 & 0.7910 & 0.5403 & 0.4077 & 0.4803 \\
          & MARLFS & 0.6862 & 0.1030 & 0.7022 & 0.1038 & 0.6246 & 0.1615 & 0.0833 & 0.0903 & 0.7898 & 0.5416 & 0.4235 & 0.4969 \\
    \cmidrule(lr){2-14}
          & CRAFT & \cellcolor{best}\textbf{0.7299*} & \cellcolor{best}\textbf{0.0966*} & \cellcolor{best}\textbf{0.7428*} & \cellcolor{best}\textbf{0.0980*} & \cellcolor{best}\textbf{0.6291*} & \cellcolor{best}\textbf{0.1611} & \cellcolor{best}\textbf{0.1769*} & \cellcolor{best}\textbf{0.1836*} & \cellcolor{best}\textbf{0.8104*} & \cellcolor{best}\textbf{0.5202*} & 0.4289 & 0.4972 \\
    \midrule
    \midrule
    \multirow{15}[2]{*}{\begin{sideways}DCN\end{sideways}} & no\_selection & 0.6659 & 0.1077 & 0.6901 & 0.1075 & 0.6279 & 0.1611 & 0.0963 & 0.1019 & 0.7926 & 0.5386 & 0.4056 & 0.4801 \\
          & LASSO & 0.6736 & 0.1068 & 0.6903 & 0.1069 & 0.6275 & 0.1611 & 0.1059 & 0.1098 & \cellcolor{second}\underline{0.8091} & \cellcolor{second}\underline{0.5224} & 0.4349 & \cellcolor{second}\underline{0.5064} \\
          & GBDT & 0.6946 & 0.1028 & 0.6969 & 0.1058 & \cellcolor{second}\underline{0.6281} & 0.1613 & 0.1002 & 0.1046 & 0.8069 & 0.5245 & 0.4321 & 0.5033 \\
          & RF & 0.6847 & 0.1031 & 0.7034 & 0.1030 & 0.6280 & 0.1614 & 0.0833 & 0.0889 & 0.7923 & 0.5388 & 0.4071 & 0.4796 \\
          & XGBoost & 0.6681 & 0.1079 & 0.6908 & 0.1074 & 0.6278 & 0.1612 & 0.0722 & 0.0789 & 0.8080 & 0.5235 & 0.4325 & 0.5036 \\
    \cmidrule(lr){2-14}
          & AutoField & \cellcolor{second}\underline{0.7126} & \cellcolor{second}\underline{0.0999} & \cellcolor{second}\underline{0.7410} & \cellcolor{second}\underline{0.0984} & 0.6257 & \cellcolor{best}\textbf{0.1609} & \cellcolor{second}\underline{0.1197} & \cellcolor{best}\textbf{0.1538} & 0.7978 & 0.5339 & 0.4171 & 0.4889 \\
          & AdaFS & 0.6751 & 0.1050 & 0.6997 & 0.1040 & 0.6235 & 0.1614 & 0.0593 & 0.0633 & 0.7868 & 0.5457 & 0.3989 & 0.4729 \\
          & LPFS & 0.6614 & 0.1063 & 0.6903 & 0.1058 & 0.6278 & 0.1622 & 0.0902 & 0.0943 & 0.7929 & 0.5383 & 0.4062 & 0.4795 \\
          & OptFS & 0.6838 & 0.1050 & 0.7190 & 0.1020 & 0.6232 & 0.1622 & 0.0772 & 0.1121 & 0.7472 & 0.5807 & 0.4007 & 0.4673 \\
          & SHARK & 0.6648 & 0.1083 & 0.6913 & 0.1070 & 0.6269 & 0.1612 & 0.0951 & 0.1005 & 0.8085 & 0.5232 & \cellcolor{second}\underline{0.4352} & 0.5060 \\
          & SFS & 0.6705 & 0.1078 & 0.6917 & 0.1069 & 0.6270 & 0.1614 & 0.1041 & 0.1078 & 0.7922 & 0.5392 & 0.4080 & 0.4798 \\
    \cmidrule(lr){2-14}
          & MMMB & 0.6675 & 0.1073 & 0.6920 & 0.1071 & 0.6272 & 0.1612 & 0.1106 & 0.1161 & 0.7923 & 0.5388 & 0.4071 & 0.4796 \\
          & MNMI-CFS & 0.6650 & 0.1085 & 0.6912 & 0.1067 & 0.6279 & 0.1613 & 0.0922 & 0.0975 & 0.7923 & 0.5388 & 0.4071 & 0.4796 \\
          & MARLFS & 0.6919 & 0.1024 & 0.6971 & 0.1054 & 0.6232 & 0.1615 & 0.0833 & 0.0911 & 0.7981 & 0.5333 & 0.4177 & 0.4898 \\
    \cmidrule(lr){2-14}
          & CRAFT & \cellcolor{best}\textbf{0.7223*} & \cellcolor{best}\textbf{0.0979*} & \cellcolor{best}\textbf{0.7432*} & \cellcolor{best}\textbf{0.0978*} & \cellcolor{best}\textbf{0.6289*} & \cellcolor{second}\underline{0.1611} & \cellcolor{best}\textbf{0.1212*} & \cellcolor{second}\underline{0.1457} & \cellcolor{best}\textbf{0.8098*} & \cellcolor{best}\textbf{0.5211*} & \cellcolor{best}\textbf{0.4506*} & \cellcolor{best}\textbf{0.5255*} \\
    \midrule
    \midrule
    \multirow{15}[2]{*}{\begin{sideways}DeepFM\end{sideways}} & no\_selection & 0.6671 & 0.1071 & 0.6955 & 0.1055 & 0.6231 & 0.1615 & 0.1679 & 0.1721 & 0.7919 & 0.5394 & 0.4077 & 0.4796 \\
          & LASSO & 0.6800 & 0.1047 & 0.6944 & 0.1056 & 0.6236 & 0.1613 & 0.1764 & 0.1802 & 0.8053 & 0.5262 & 0.4247 & 0.4962 \\
          & GBDT & 0.6940 & 0.1022 & 0.6987 & 0.1047 & 0.6242 & 0.1612 & \cellcolor{best}\textbf{0.1774} & \cellcolor{best}\textbf{0.1810} & \cellcolor{second}\underline{0.8059} & \cellcolor{second}\underline{0.5253} & \cellcolor{second}\underline{0.4322} & \cellcolor{second}\underline{0.5028} \\
          & RF & 0.6884 & 0.1015 & 0.7058 & 0.1022 & 0.6239 & 0.1613 & 0.1530 & 0.1591 & 0.7911 & 0.5402 & 0.4074 & 0.4811 \\
          & XGBoost & 0.6671 & 0.1073 & 0.6969 & 0.1052 & 0.6246 & \cellcolor{second}\underline{0.1613} & 0.1524 & 0.1558 & 0.8046 & 0.5268 & 0.4245 & 0.4975 \\
    \cmidrule(lr){2-14}
          & AutoField & \cellcolor{second}\underline{0.7233} & \cellcolor{second}\underline{0.0981} & \cellcolor{second}\underline{0.7385} & \cellcolor{second}\underline{0.0987} & 0.6249 & 0.1615 & 0.1303 & 0.1343 & 0.7969 & 0.5347 & 0.4133 & 0.4864 \\
          & AdaFS & 0.6744 & 0.1056 & 0.6992 & 0.1044 & 0.6213 & 0.1615 & 0.0653 & 0.0694 & 0.7843 & 0.5488 & 0.3972 & 0.4704 \\
          & LPFS & 0.6610 & 0.1080 & 0.6973 & 0.1066 & \cellcolor{second}\underline{0.6253} & 0.1699 & 0.1386 & 0.1468 & 0.7919 & 0.5394 & 0.4069 & 0.4785 \\
          & OptFS & 0.6792 & 0.1075 & 0.7193 & 0.1012 & 0.6083 & 0.1647 & 0.0697 & 0.1027 & 0.7465 & 0.5813 & 0.3955 & 0.4625 \\
          & SHARK & 0.6688 & 0.1073 & 0.6946 & 0.1056 & 0.6252 & 0.1615 & 0.0963 & 0.1004 & 0.8050 & 0.5266 & 0.4246 & 0.4966 \\
          & SFS & 0.6655 & 0.1075 & 0.6974 & 0.1049 & 0.6248 & 0.1614 & 0.1235 & 0.1284 & 0.7914 & 0.5401 & 0.4094 & 0.4836 \\
    \cmidrule(lr){2-14}
          & MMMB & 0.6671 & 0.1070 & 0.6949 & 0.1055 & 0.6231 & 0.1614 & 0.1682 & 0.1729 & 0.7911 & 0.5402 & 0.4074 & 0.4811 \\
          & MNMI-CFS & 0.6681 & 0.1066 & 0.6949 & 0.1056 & 0.6242 & 0.1614 & 0.1626 & 0.1671 & 0.7911 & 0.5402 & 0.4074 & 0.4811 \\
          & MARLFS & 0.6854 & 0.1033 & 0.7120 & 0.1026 & 0.6214 & 0.1615 & 0.1564 & 0.1598 & 0.7940 & 0.5376 & 0.4085 & 0.4822 \\
    \cmidrule(lr){2-14}
          & CRAFT & \cellcolor{best}\textbf{0.7260*} & \cellcolor{best}\textbf{0.0975*} & \cellcolor{best}\textbf{0.7434*} & \cellcolor{best}\textbf{0.0971*} & \cellcolor{best}\textbf{0.6278*} & \cellcolor{best}\textbf{0.1612} & \cellcolor{second}\underline{0.1769} & \cellcolor{second}\underline{0.1809} & \cellcolor{best}\textbf{0.8086*} & \cellcolor{best}\textbf{0.5235*} & \cellcolor{best}\textbf{0.4515*} & \cellcolor{best}\textbf{0.5129*} \\
    \midrule
    \midrule
    \multirow{15}[2]{*}{\begin{sideways}MACR\end{sideways}} & no\_selection & 0.6703 & 0.1068 & 0.6939 & 0.1061 & 0.6277 & 0.1613 & 0.0755 & 0.0848 & 0.7914 & 0.5400 & 0.4039 & 0.4774 \\
          & LASSO & 0.6783 & 0.1055 & 0.6969 & 0.1051 & 0.6267 & 0.1616 & 0.0761 & 0.0870 & 0.8064 & 0.5246 & 0.4285 & 0.5004 \\
          & GBDT & 0.6896 & 0.1029 & 0.7219 & 0.1008 & 0.6272 & 0.1612 & 0.0826 & 0.0917 & 0.8070 & 0.5247 & 0.4300 & 0.5018 \\
          & RF & 0.6885 & 0.1017 & 0.7047 & 0.1023 & 0.6272 & 0.1615 & 0.0731 & 0.0834 & 0.7908 & 0.5406 & 0.4053 & 0.4775 \\
          & XGBoost & 0.6722 & 0.1064 & 0.7217 & 0.1008 & 0.6273 & 0.1613 & 0.0876 & 0.0964 & 0.8051 & 0.5260 & 0.4292 & 0.5009 \\
    \cmidrule(lr){2-14}
          & AutoField & \cellcolor{second}\underline{0.7277} & \cellcolor{second}\underline{0.0976} & \cellcolor{second}\underline{0.7416} & \cellcolor{best}\textbf{0.0984} & 0.6269 & 0.1614 & \cellcolor{second}\underline{0.0903} & 0.0998 & 0.8059 & 0.5258 & 0.4288 & 0.5014 \\
          & AdaFS & 0.6759 & 0.1047 & 0.7014 & 0.1034 & 0.6251 & 0.1615 & 0.0646 & 0.0716 & 0.7856 & 0.5474 & 0.3983 & 0.4734 \\
          & LPFS & 0.6673 & 0.1059 & 0.6937 & 0.1054 & 0.6263 & 0.1639 & 0.0650 & 0.0701 & 0.7915 & 0.5399 & 0.4052 & 0.4769 \\
          & OptFS & 0.6902 & 0.1035 & 0.7208 & 0.1013 & 0.6232 & 0.1619 & 0.0770 & \cellcolor{second}\underline{0.1118} & 0.7925 & 0.5389 & 0.4127 & 0.4853 \\
          & SHARK & 0.6737 & 0.1061 & 0.6966 & 0.1053 & 0.6268 & 0.1614 & 0.0734 & 0.0834 & \cellcolor{second}\underline{0.8074} & \cellcolor{second}\underline{0.5242} & \cellcolor{second}\underline{0.4330} & \cellcolor{second}\underline{0.5034} \\
          & SFS & 0.6695 & 0.1069 & 0.6953 & 0.1053 & 0.6271 & \cellcolor{best}\textbf{0.1612} & 0.0901 & 0.0978 & 0.7905 & 0.5411 & 0.4043 & 0.4779 \\
    \cmidrule(lr){2-14}
          & MMMB & 0.6668 & 0.1077 & 0.6951 & 0.1058 & 0.6268 & 0.1615 & 0.0814 & 0.0918 & 0.7908 & 0.5406 & 0.4053 & 0.4775 \\
          & MNMI-CFS & 0.6696 & 0.1066 & 0.6946 & 0.1059 & \cellcolor{second}\underline{0.6277} & 0.1614 & 0.0684 & 0.0765 & 0.7908 & 0.5406 & 0.4053 & 0.4775 \\
          & MARLFS & 0.6945 & 0.1017 & 0.7073 & 0.1030 & 0.6260 & 0.1614 & 0.0751 & 0.0857 & 0.7965 & 0.5349 & 0.4190 & 0.4921 \\
    \cmidrule(lr){2-14}
          & CRAFT & \cellcolor{best}\textbf{0.7289*} & \cellcolor{best}\textbf{0.0971*} & \cellcolor{best}\textbf{0.7471*} & \cellcolor{second}\underline{0.0985} & \cellcolor{best}\textbf{0.6284*} & \cellcolor{second}\underline{0.1613} & \cellcolor{best}\textbf{0.0930*} & \cellcolor{best}\textbf{0.1223*} & \cellcolor{best}\textbf{0.8100*} & \cellcolor{best}\textbf{0.5211*} & \cellcolor{best}\textbf{0.4415*} & \cellcolor{best}\textbf{0.5167*} \\
    \midrule
    \midrule
    \multirow{15}[2]{*}{\begin{sideways}CAGED\end{sideways}} & no\_selection & 0.7086 & 0.1004 & 0.7237 & 0.1007 & 0.6161 & 0.1624 & 0.0499 & 0.0527 & 0.7910 & 0.5414 & 0.4096 & 0.4829 \\
          & LASSO & 0.7074 & 0.0999 & 0.7222 & 0.1007 & 0.6164 & 0.1623 & 0.0485 & 0.0511 & 0.7958 & 0.5366 & 0.4142 & 0.4875 \\
          & GBDT & 0.7074 & 0.1004 & 0.7243 & 0.1002 & 0.6159 & 0.1622 & 0.0542 & 0.0568 & \cellcolor{second}\underline{0.8043} & \cellcolor{second}\underline{0.5275} & 0.4253 & \cellcolor{second}\underline{0.4989} \\
          & RF & 0.7185 & 0.0976 & 0.7334 & 0.0990 & 0.6163 & 0.1626 & 0.0449 & 0.0477 & 0.7915 & 0.5408 & 0.4093 & 0.4839 \\
          & XGBoost & 0.7067 & 0.1007 & 0.7248 & 0.1002 & 0.6212 & 0.1619 & 0.0321 & 0.0356 & 0.8039 & 0.5277 & \cellcolor{best}\textbf{0.4262} & 0.4973 \\
    \cmidrule(lr){2-14}
          & AutoField & \cellcolor{second}\underline{0.7274} & \cellcolor{second}\underline{0.0974} & \cellcolor{second}\underline{0.7384} & \cellcolor{second}\underline{0.0986} & 0.6159 & 0.1626 & 0.0480 & 0.0506 & 0.7913 & 0.5408 & 0.4115 & 0.4857 \\
          & AdaFS & 0.6917 & 0.1015 & 0.7168 & 0.1010 & 0.6174 & \cellcolor{second}\underline{0.1618} & 0.0654 & 0.0678 & 0.7862 & 0.5474 & 0.4041 & 0.4774 \\
          & LPFS & 0.7068 & 0.0998 & 0.7222 & 0.1002 & \cellcolor{second}\underline{0.6268} & 0.1625 & \cellcolor{best}\textbf{0.0739} & \cellcolor{second}\underline{0.0745} & 0.7914 & 0.5408 & 0.4099 & 0.4834 \\
          & OptFS & 0.7067 & 0.1007 & 0.7255 & 0.1002 & 0.6137 & 0.1630 & 0.0462 & 0.0433 & 0.6995 & 0.6168 & 0.3375 & 0.4089 \\
          & SHARK & 0.7074 & 0.1004 & 0.7249 & 0.1004 & 0.6210 & 0.1619 & 0.0500 & 0.0531 & 0.7959 & 0.5368 & 0.4108 & 0.4855 \\
          & SFS & 0.7047 & 0.1007 & 0.7237 & 0.1004 & 0.6162 & 0.1625 & 0.0439 & 0.0468 & 0.7914 & 0.5408 & 0.4090 & 0.4833 \\
    \cmidrule(lr){2-14}
          & MMMB & 0.7064 & 0.1011 & 0.7229 & 0.1004 & 0.6158 & 0.1621 & 0.0547 & 0.0569 & 0.7915 & 0.5408 & 0.4093 & 0.4839 \\
          & MNMI-CFS & 0.7073 & 0.1005 & 0.7231 & 0.1004 & 0.6165 & 0.1627 & 0.0438 & 0.0465 & 0.7915 & 0.5408 & 0.4093 & 0.4839 \\
          & MARLFS & 0.7064 & 0.1005 & 0.7210 & 0.1005 & 0.6169 & 0.1624 & 0.0434 & 0.0470 & 0.8040 & 0.5283 & 0.4240 & 0.4954 \\
    \cmidrule(lr){2-14}
          & CRAFT & \cellcolor{best}\textbf{0.7331*} & \cellcolor{best}\textbf{0.0960*} & \cellcolor{best}\textbf{0.7471*} & \cellcolor{best}\textbf{0.0973*} & \cellcolor{best}\textbf{0.6285*} & \cellcolor{best}\textbf{0.1616*} & \cellcolor{second}\underline{0.0718} & \cellcolor{best}\textbf{0.0857*} & \cellcolor{best}\textbf{0.8081*} & \cellcolor{best}\textbf{0.5271*} & \cellcolor{second}\underline{0.4261} & \cellcolor{best}\textbf{0.5034*} \\
    \bottomrule
    \end{tabular}}%
  \label{tab:all-backbone-result}%
\end{table*}%

\section{Computational Efficiency Analysis}
\label{app:runtime}

Figure~\ref{fig:complexity} compares the computational efficiency of \shortname{} against representative feature selection baselines on AliExpress-US with the Wide\&Deep backbone. Training time includes the full selection procedure (if applicable) and model training.

Despite incorporating differentiable structure learning, \shortname{} achieves comparable average training and inference time to established methods. This indicates that learning and propagating over a feature dependency graph does not incur noticeable runtime overhead relative to strong baselines, supporting the practical applicability of \shortname{} for large-scale recommendation systems.

\section{Comprehensive Ablation Analysis}
\label{app:ablation}

\subsection{Component Ablation Study}
To quantify the contribution of each component in \shortname{}, we conduct experiments on the following model variants.
\begin{itemize}[leftmargin=*]
\item \textbf{w/o graph} removes all dependency-graph modules, including DFSL, RCGP, and the graph-dependent intervention-credit computation in IHCR, leaving only the feature selection controller.
This variant is essentially equivalent to AutoField~\cite{wang2022autofield}.
\item \textbf{w/o RCGP} replaces the LightGCN propagation with a simple weighted sum of parent node embeddings, removing the residual connections and the learnable layer combination mechanism from LightGCN~\cite{he2020lightgcn}.
\item \textbf{w/o IHCR} disables the alignment between path-reallocated intervention credit and selection weights. The learned structure influences the backbone through graph propagation only, while the gates receive no explicit credit-alignment signal.
\item \textbf{w/o Allocation} removes hierarchical credit allocation and aligns the feature gates with the raw unified intervention credit $\tau(X_i)$ instead of the allocated credit $R^{(T)}_i$ in Equation \ref{eq:loss_align}.
\end{itemize}

From results on AliExpress-US in Table~\ref{tab:ablation}, we observe that:
\begin{enumerate}[leftmargin=*]
\item The complete \shortname{} model consistently achieves the best performance across the evaluated backbones.
\item Removing the dependency-graph components (\textbf{w/o graph}) reduces the model to a gate-based selector. Although this variant still outperforms most baselines, it falls short of the full model due to the lack of explicit dependency-based credit guidance.
\item Removing IHCR (\textbf{w/o IHCR}) yields the largest performance drop. In this setting, the graph and gates are trained independently. Without supervision signals from alignment loss, graph propagation introduces noise that corrupts the feature selection gates, preventing the model from identifying informative features.
\item Simplifying LightGCN propagation (\textbf{w/o RCGP}) yields a smaller degradation, showing that a proper graph propagation method helps to effectively generate feature representations according to the learned graph.
\item Structure-aware allocation provides an additional refinement. Disabling hierarchical allocation (\textbf{w/o Allocation}) slightly hurts performance but still outperforms the other ablations, supporting the incremental value of reallocating nodal credit along dependency paths.
\end{enumerate}
Overall, the ablation study collectively validates the indispensable contributions of each component within \shortname{}.

\subsection{Dependency-Graph Pipeline Replacement}

\begin{table}[!t]
  \centering
  \renewcommand{\arraystretch}{0.85}
  \caption{Effect of graph-learning pipeline replacement on MovieLens-1M. All variants keep the remaining feature-selection framework fixed. Best and second-best results are marked with darker and lighter shading, respectively.}
  \setlength{\tabcolsep}{2pt}
  {
    \fontsize{8}{9}\selectfont
    \begin{tabular}{@{}cl|cccc@{}}
    \toprule
    \multicolumn{2}{c|}{\multirow{2}[4]{*}{\textbf{Graph Pipeline}}} & \multicolumn{4}{c}{\textbf{MovieLens-1M}} \\
    \cmidrule(lr){3-6}
          &       & \textbf{AUC}$\uparrow$ & Loss$\downarrow$ & NDCG@5$\uparrow$ & NDCG@10$\uparrow$ \\
    \midrule
    \multirow{3}[2]{*}{Wide\&Deep} & DAG-GNN & 0.8023 & 0.5290 & 0.3881 & 0.4211 \\
          & CORE & \cellcolor{second}\underline{0.8068} & \cellcolor{second}\underline{0.5245} & \cellcolor{best}\textbf{0.4315} & \cellcolor{best}\textbf{0.5172} \\
          & DFSL+RCGP & \cellcolor{best}\textbf{0.8104} & \cellcolor{best}\textbf{0.5202} & \cellcolor{second}\underline{0.4289} & \cellcolor{second}\underline{0.4972} \\
    \midrule
    \multirow{3}[2]{*}{DCN} & DAG-GNN & 0.8074 & 0.5244 & \cellcolor{second}\underline{0.4342} & \cellcolor{second}\underline{0.5061} \\
          & CORE & \cellcolor{second}\underline{0.8090} & \cellcolor{second}\underline{0.5224} & 0.4337 & 0.5002 \\
          & DFSL+RCGP & \cellcolor{best}\textbf{0.8098} & \cellcolor{best}\textbf{0.5211} & \cellcolor{best}\textbf{0.4506} & \cellcolor{best}\textbf{0.5255} \\
    \midrule
    \multirow{3}[2]{*}{DeepFM} & DAG-GNN & 0.8037 & 0.5279 & 0.3673 & 0.3973 \\
          & CORE & \cellcolor{second}\underline{0.8050} & \cellcolor{second}\underline{0.5260} & \cellcolor{second}\underline{0.4238} & \cellcolor{second}\underline{0.4976} \\
          & DFSL+RCGP & \cellcolor{best}\textbf{0.8086} & \cellcolor{best}\textbf{0.5235} & \cellcolor{best}\textbf{0.4515} & \cellcolor{best}\textbf{0.5129} \\
    \midrule
    \multirow{3}[2]{*}{MACR} & DAG-GNN & 0.8063 & 0.5252 & 0.4314 & 0.5017 \\
          & CORE & \cellcolor{second}\underline{0.8068} & \cellcolor{second}\underline{0.5247} & \cellcolor{second}\underline{0.4344} & \cellcolor{second}\underline{0.5080} \\
          & DFSL+RCGP & \cellcolor{best}\textbf{0.8100} & \cellcolor{best}\textbf{0.5211} & \cellcolor{best}\textbf{0.4415} & \cellcolor{best}\textbf{0.5167} \\
    \midrule
    \multirow{3}[2]{*}{CAGED} & DAG-GNN & 0.8014 & 0.5376 & 0.3852 & 0.4583 \\
          & CORE & \cellcolor{second}\underline{0.8031} & \cellcolor{second}\underline{0.5283} & \cellcolor{best}\textbf{0.4283} & \cellcolor{second}\underline{0.4916} \\
          & DFSL+RCGP & \cellcolor{best}\textbf{0.8081} & \cellcolor{best}\textbf{0.5271} & \cellcolor{second}\underline{0.4261} & \cellcolor{best}\textbf{0.5034} \\
    \bottomrule
    \end{tabular}}%
  \label{tab:graph_replace}%
\end{table}%

We further assess the effectiveness of the feature-selection-oriented dependency-graph pipeline in \shortname{} by replacing it with generic directed-structure learning implementations while keeping the remaining feature selector unchanged. We consider two implementation-level variants with different replacement scopes.

\begin{itemize}[leftmargin=*]

\item \textbf{\shortname{} (DAG-GNN)} replaces the DFSL/RCGP-related graph implementation with a DAG-GNN-style module~\cite{yu2019daggnn}, changing both structure learning and graph propagation. This variant evaluates whether a generic directed-structure pipeline can substitute our feature-selection-oriented design.

\item \textbf{\shortname{} (CORE)} replaces the differentiable edge learner in DFSL with a DQN-based policy inspired by CORE~\cite{sauter2024core}. Instead of using three-way edge logits with Gumbel-Softmax relaxation, this variant formulates edge construction as a sequential decision process, where the DQN policy learns directed relationships between feature nodes. This variant isolates the efficiency and optimization benefits of our differentiable edge-learning strategy.

\end{itemize}

Due to the higher computational cost of these alternatives, especially the DQN-based policy in \textbf{\shortname{} (CORE)}, we conduct this comparison on MovieLens-1M, the smallest graph setting in our experiments, and report the results in Table~\ref{tab:graph_replace}. The full \shortname{} consistently outperforms both variants, improving the average AUC over \textbf{\shortname{} (DAG-GNN)} and \textbf{\shortname{} (CORE)} by $0.0052$ and $0.0032$, respectively. Moreover, \shortname{} requires only $0.28\times$ the training time of \textbf{\shortname{} (CORE)}.

These replacement results complement the \textbf{w/o graph} and \textbf{w/o RCGP} ablations.
They show that the differentiable, recommendation-coupled DFSL/RCGP design better balances predictive effectiveness and training efficiency while learning feature dependencies for the selection objective.

\section{Detailed Hyper-parameter Analysis}
\label{app:hyper_param}
In this section, we investigate the sensitivity of \shortname{} to its key hyper-parameters on the AliExpress-US dataset, using Wide\&Deep as the backbone. We focus on the feature budget $K$ and the loss balancing coefficients, $\lambda_{\text{graph}}$ and $\lambda_{\text{align}}$.

\begin{figure}[!t]
    \centering
    \includegraphics[height=0.25\textheight, trim=7 10 13 10,clip]{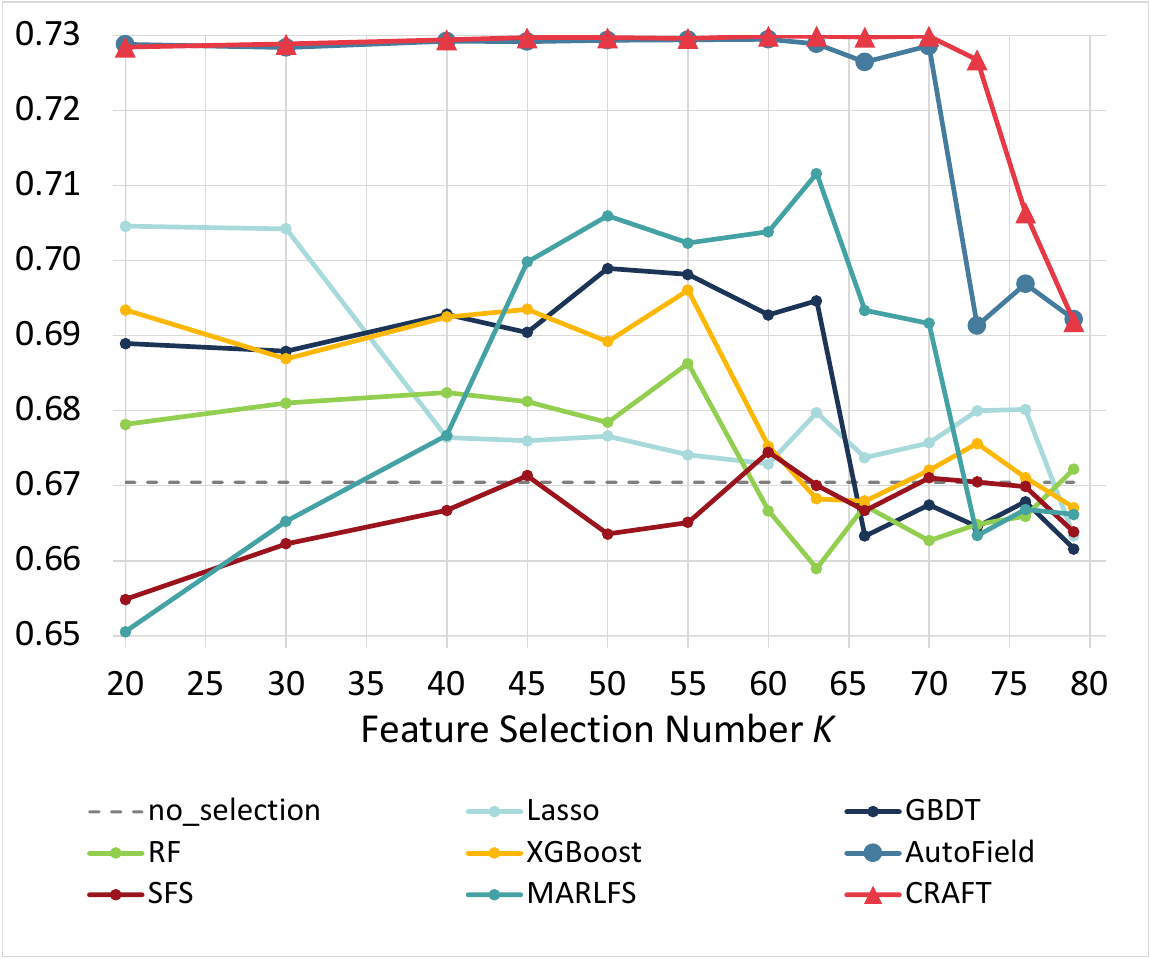}
    \caption{Full AUC comparison under varying feature budgets $K$ on AliExpress-US with Wide\&Deep.}
    \label{fig:hyper_full_k}
\end{figure}

Figure~\ref{fig:hyper_full_k} plots the AUC of several methods as the feature budget, $K$, varies. The performance of using all features (\textit{no\_selection}) is shown as a dashed line for reference. We can observe:

\begin{itemize}[leftmargin=*]
\item Our proposed model, \shortname{}, consistently outperforms all baselines across nearly the entire range of $K$. It demonstrates strong stability, maintaining a top-tier AUC level (around 0.73) before declining only when nearly all features are selected ($K > 70$).

\item AutoField, while competitive at certain points, exhibits significant instability, with sharp performance degradation around $K=63$ and $K=66$. This finding highlights the stability advantage of our approach; by modeling the dependency graph, \shortname{} can robustly discern accurate credits under the complex feature interactions that arise in high-dimensional feature spaces, a task where flat score-only mechanisms falter.

\item The remaining methods generally show lower performance and varying trends. MARLFS's performance rises to a peak between $K{=}45$ and $63$ before declining. Simpler methods like Lasso and SFS fail to achieve competitive results as $K$ increases. Notably, most baselines not only underperform \shortname{} but also fall below the \textit{no\_selection} baseline at higher values of $K$.
\end{itemize}

Overall, these results corroborate the conclusion from the main text: \shortname{} successfully identifies a compact yet highly informative feature subset, while demonstrating significantly less sensitivity to the precise value of $K$ compared to existing baselines.

\begin{figure}[!t]
    \centering
    \includegraphics[width=0.3\textwidth, trim=5 9 6 5, clip]{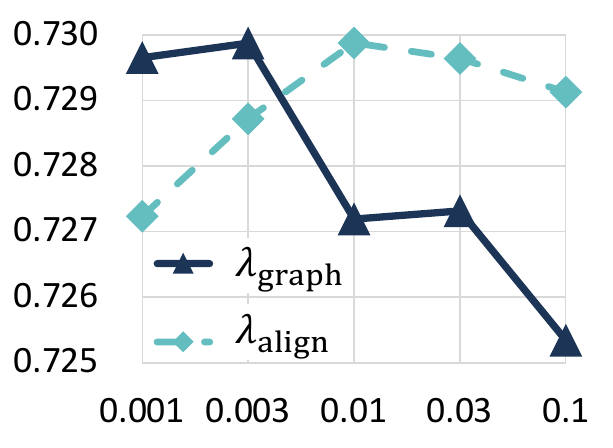}
    \caption{AUC sensitivity of \shortname{} to $\lambda_{\text{graph}}$ and $\lambda_{\text{align}}$ on AliExpress-US with Wide\&Deep.}
    \label{fig:hyper_lambda}
\end{figure}

Figure~\ref{fig:hyper_lambda} further reports the sensitivity of \shortname{} to the loss balancing coefficients. The model performs best with $\lambda_{\text{graph}}=0.003$ and $\lambda_{\text{align}}=0.01$.
Increasing $\lambda_{\text{graph}}$ sharply reduces performance, likely because over-regularization from the sparsity penalty in $\mathcal{L}_{\text{graph}}$ prunes useful dependency edges. Performance also degrades when $\lambda_{\text{align}}$ is too small because this term links intervention-derived credit with gate optimization, weakening the field-level correction signal for gate weights.

\section{Case Study of the Learned Dependency Graph on AliCCP}
\label{app:case}

To complement the case study in the main text, this section presents the complete feature-level dependency graph learned by \shortname{} on the AliCCP dataset, together with the detailed feature information used in our analysis.

\begin{figure}[!t]
    \centering
    \includegraphics[width=\linewidth]{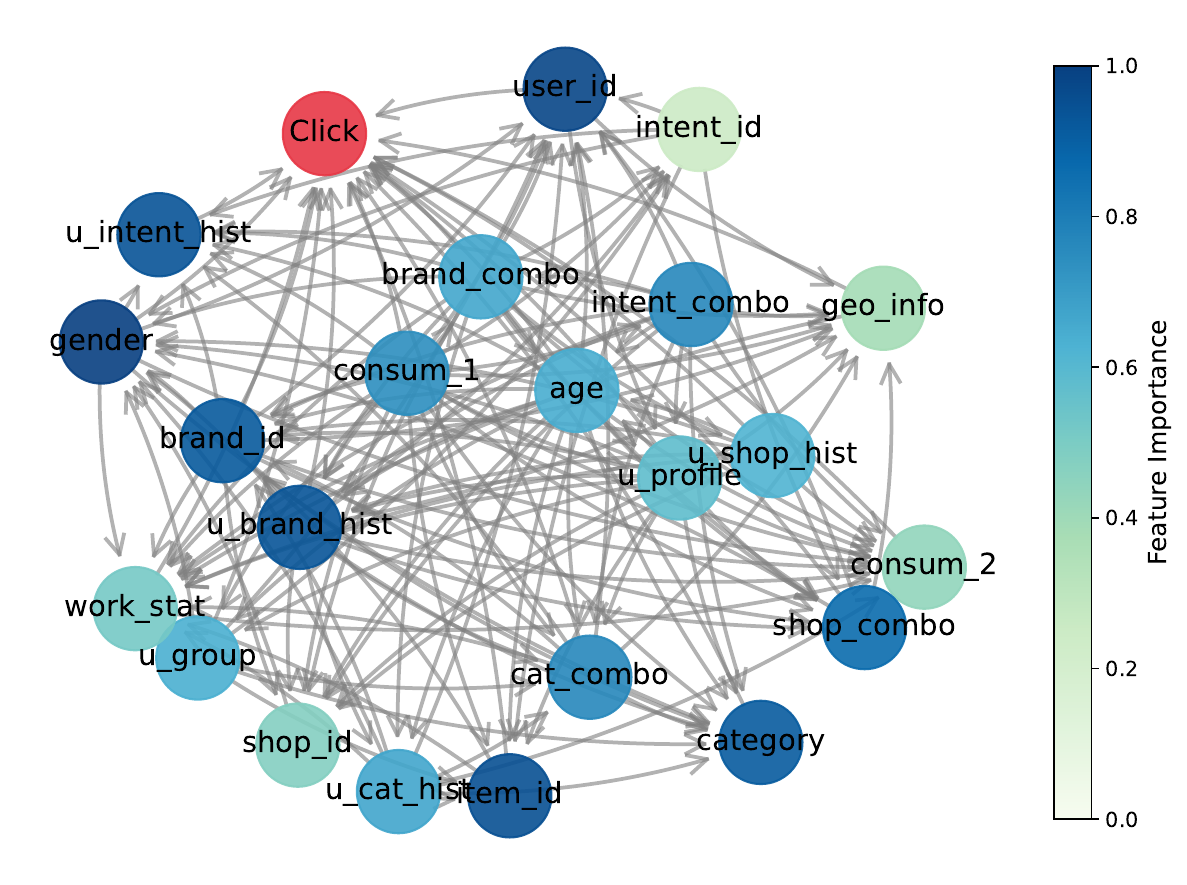}
    \caption{The complete learned dependency graph on AliCCP. The red node represents the target variable (\texttt{Click}); other nodes are input features colored by their learned selection weights (color bar on the right).}
    \label{fig:case_append}
\end{figure}

Figure~\ref{fig:case_append} visualizes the learned directed dependency structure, where node color indicates the learned feature-selection weight. Table~\ref{tab:feature_map} maps feature IDs to their semantic names and reports the selection weights learned by \shortname{} and AutoField. Within each method's ranking, \shortname{} places \texttt{u\_brand\_hist} and \texttt{u\_shop\_hist} 5th and 16th, up from 21st and 22nd under AutoField, while placing \texttt{shop\_id} 19th instead of 6th.

\begin{table}[!t]
  \centering
  \caption{Mapping between feature IDs and feature names in AliCCP, along with feature-selection weights learned by \shortname{} and AutoField.}
  \setlength{\tabcolsep}{3pt}
  {
    \small
    \begin{tabular}{llcc}
    \toprule
    \textbf{Feature Field ID} & \textbf{Feature Name} & \textbf{CRAFT} & \textbf{AutoField} \\
    \midrule
    124   & gender & 1.0000  & 0.9483  \\
    101   & user\_id & 0.9770  & 0.7931  \\
    205   & item\_id & 0.9469  & 0.9086  \\
    150\_14 & u\_intent\_hist & 0.9351  & 0.8570  \\
    127\_14 & u\_brand\_hist & 0.9334  & 0.7535  \\
    216   & brand\_id & 0.9171  & 0.9603  \\
    206   & category & 0.9119  & 1.0000  \\
    509   & shop\_combo & 0.8614  & 0.9166  \\
    853   & intent\_combo & 0.7634  & 0.9402  \\
    508   & cat\_combo & 0.7625  & 0.9910  \\
    126   & consum\_1 & 0.7398  & 0.9377  \\
    109\_14 & u\_cat\_hist & 0.6656  & 0.8535  \\
    702   & brand\_combo & 0.6603  & 0.8935  \\
    125   & age   & 0.6420  & 0.9165  \\
    122   & u\_group & 0.6330  & 0.9125  \\
    110\_14 & u\_shop\_hist & 0.6175  & 0.6859  \\
    121   & u\_profile & 0.5746  & 0.9126  \\
    128   & work\_stat & 0.5129  & 0.9333  \\
    207   & shop\_id & 0.4744  & 0.9396  \\
    127   & consum\_2 & 0.4349  & 0.9097  \\
    129   & geo\_info & 0.3857  & 0.9189  \\
    210   & intent\_id & 0.2438  & 0.8141  \\
    \bottomrule
    \end{tabular}}%
  \label{tab:feature_map}%
\end{table}%

\end{document}